\newif\ifdraftlayout
\draftlayoutfalse
\ifdraftlayout
\documentclass[10pt,twocolumn,letterpaper]{article}
\else
\documentclass[journal,10pt,letterpaper]{IEEEtran}
\fi
\ifdraftlayout
\usepackage[letterpaper,margin=0.7in,columnsep=0.24in]{geometry}
\newenvironment{IEEEkeywords}{\par\noindent\textit{Index Terms}---}{\par}

\fi
\usepackage[T1]{fontenc}
\usepackage[utf8]{inputenc}
\usepackage{times,amsmath,amssymb,graphicx,booktabs,array}
\usepackage{microtype}
\usepackage[hidelinks]{hyperref}
\hypersetup{pdftitle={Rethinking Isotropic Resampling: Training-Free Native-Grid Segmentation of Thick-Slice Brain Tumor MRI},pdfauthor={Rihui Zhang, Zhenyu Yang, Mengqi Lou, Xueling Zhang, Chulong Zhang, Pulin Sun, Feiyang Du, Zhifeng Wang, Fang-Fang Yin, and Yi Yang}}
\graphicspath{{./}}
\begin{document}

\title{Rethinking Isotropic Resampling: Training-Free Native-Grid Segmentation of Thick-Slice Brain Tumor MRI}
\author{Rihui Zhang, Zhenyu Yang, Mengqi Lou, Xueling Zhang, Chulong Zhang, Pulin Sun, Feiyang Du, Zhifeng Wang, Fang-Fang Yin, and Yi Yang%
\thanks{Corresponding author: Yi Yang (e-mail: yangyiys@whu.edu.cn).}%
\thanks{Rihui Zhang is with the School of Physics and Technology, Wuhan University, Wuhan, Hubei, China (e-mail: rihui.zhang@whu.edu.cn).}%
\thanks{Zhenyu Yang, Mengqi Lou, Feiyang Du, and Fang-Fang Yin are with the Medical Physics Graduate Program, Duke Kunshan University, Kunshan, Jiangsu, China (e-mails: zhenyu.yang@dukekunshan.edu.cn; mengqi.lou@dukekunshan.edu.cn; feiyang.du@dukekunshan.edu.cn; \mbox{fangfang.yin@duke.edu}). Zhenyu Yang and Fang-Fang Yin are also with the Jiangsu Provincial University Key (Construction) Laboratory for Smart Diagnosis and Treatment of Lung Cancer, Duke Kunshan University, Kunshan, Jiangsu, China.}%
\thanks{Xueling Zhang is with the Electrical and Computer Engineering Graduate Program, Duke Kunshan University, Kunshan, Jiangsu, China (e-mail: xueling.zhang@dukekunshan.edu.cn).}%
\thanks{Chulong Zhang is with the Department of Health Technology and Informatics, The Hong Kong Polytechnic University, Hong Kong SAR, China (e-mail: chulong.zhang@connect.polyu.hk).}%
\thanks{Pulin Sun is with the Department of Diagnostic Radiology, The University of Hong Kong, Hong Kong SAR, China (e-mail: pulin.sun@connect.hku.hk).}%
\thanks{Zhifeng Wang is with Duke Kunshan University, Kunshan, Jiangsu, China (e-mail: zhifeng.wang@dukekunshan.edu.cn).}%
\thanks{Yi Yang is with the School of Physics and Technology, Wuhan University, Wuhan, Hubei, China, and with the Institute of Medicine and Physics, Renmin Hospital of Wuhan University, Wuhan, Hubei, China.}}
\markboth{IEEE Transactions on Medical Imaging}{Rethinking Isotropic Resampling for Thick-Slice Brain Tumor MRI}
\maketitle
\begin{abstract}
Segmentation networks for brain tumor MRI are typically trained on 1-mm isotropic volumes, whereas clinical scans often have a slice spacing of 5--7~mm. Because their spatial operations are defined in voxels, clinical scans are resampled to the training grid at the cost of altering the acquired image. We developed a training-free physical-space conversion that executes a pretrained network on the native acquired grid. The conversion derives the physical scale of each spatial operation (kernel sampling, encoder strides, sliding windows, and decoder alignment) from the stored voxel spacing. The learned weights remain unchanged, and the original network is reproduced exactly at 1~mm. The conversion was applied to three networks differing only in kernel parameterization (a discrete voxel kernel and two continuous millimeter kernels) and to nnU-Net. With unconverted inference on 29 thick-slice glioma scans, the enhancing-tumor Dice of all three networks fell to at most 24.32\%, including those with kernels defined in millimeters. With conversion, the Dice of native-grid inference was within 0.17--1.57 percentage points (pp) of that after isotropic resampling on these scans and within 2.52~pp in 362 external glioblastoma patients. The dependence of trained networks on voxel spacing therefore reflects the physical scale of the learned representation rather than the kernel design, and resampling recovers accuracy mainly by restoring this scale. Controlled simulations showed that image resampling and information lost during acquisition still changed the prediction after the scale was restored. Physical-space conversion therefore makes isotropic resampling optional for pretrained networks.
\end{abstract}

\section{Introduction}
Three-dimensional (3-D) convolutional neural networks (CNNs) are widely used to segment brain tumors on magnetic resonance imaging (MRI) \cite{r8}, \cite{r28}. These models are commonly trained on datasets such as the Brain Tumor Segmentation (BraTS) benchmarks, in which multiparametric images are standardized to a 1-mm isotropic grid \cite{r1}, \cite{r2}, \cite{r18}. Clinical scans, however, often combine fine in-plane sampling with a through-plane slice spacing of several millimeters \cite{r3}, \cite{r4}. Because annotated data are rarely sufficient for retraining on each protocol, a pretrained CNN is usually applied to these scans after the images are resampled to the voxel spacing used during training \cite{r5}, \cite{r6}. Conventional CNNs define their spatial operations in voxel units, so that executing a network on a grid with a different spacing changes the physical scale of every operation. Resampling corrects this physical-scale mismatch, but it also replaces the acquired intensities with interpolated values and requires mapping predictions back to the native grid. Because scale restoration and image modification occur in a single step, which physical property of a trained CNN makes resampling necessary has not been examined directly.

Medical images differ from natural images in a way that bears directly on this question. In natural images, the size of an object in pixels depends on its distance from the camera. In medical images, the voxel spacing is calibrated and stored with each scan, and anatomical structures have an absolute physical size. A CNN trained on 1-mm data may therefore encode anatomy at a fixed physical scale, and this scale would be embedded in the entire spatial hierarchy of the network. Kernel offsets govern where image features are sampled, and encoder strides determine the spacing of intermediate feature maps. Sliding windows define the physical extent of the available context, and decoder operations must remain aligned with the corresponding encoder features. Existing methods do not test this possibility. Image-based methods estimate a finer image before segmentation \cite{r4}, \cite{r19}, \cite{r25}, \cite{r26}, and network-based methods train architectures that are less sensitive to the input spacing \cite{r3}, \cite{r9}, \cite{r11}--\cite{r13}. Continuous kernels defined in millimeters address the kernel offsets but leave the strides and windows of a multiscale network defined in voxels. Training-free changes of kernel sampling and stride have been explored for pretrained networks on 2-D natural images \cite{r33}, \cite{r34}, but such images have no calibrated spacing that defines the target scale. Whether the dependence of trained CNNs on voxel spacing is a property of a particular kernel parameterization or a physical property of the learned representation has therefore not been established.

Answering this question requires restoring the physical scale of a pretrained CNN without changing its weights or the acquired image, and testing this restoration across networks whose kernels are defined in different ways. If the same loss of accuracy appeared for kernels defined in voxels and for kernels defined in millimeters, and if the same restoration removed it in every case, the dependence would reflect the physical scale of the learned representation rather than the kernel design. Such a restoration would also separate the effects that conventional resampling combines. Correcting physical-scale mismatch on an unchanged image would show how much of the accuracy recovered by resampling arises from restoring the physical scale, and the remaining difference would reflect changes introduced by image resampling. Acquisition-related information loss imposes a separate limit, because neither interpolation nor a change in network execution can recover information that was not measured. This distinction also determines whether resampling makes automated tumor volumes comparable across different slice spacings. A method that restores the physical scale of the full spatial hierarchy of a pretrained 3-D segmentation CNN without retraining has yet to be established.

Given these limitations, we aimed to develop a training-free physical-space conversion that enables existing pretrained 3-D CNNs, including nnU-Net, to operate directly on the native (i.e., acquired) grid of thick-slice brain MRI without resampling the input image. Using the stored voxel spacing, the conversion restores the physical scale across the full spatial hierarchy with frozen weights while preserving exact identity on the 1-mm training grid. Our hypothesis was that the dependence of pretrained CNNs on voxel spacing is a physical property of the learned representation, so that it is shared by networks with discrete and continuous kernels and is removed by restoring the physical scale of the full spatial hierarchy. We further hypothesized that this restoration accounts for most of the accuracy recovered by isotropic resampling, whereas the effects of image resampling and acquisition-related information loss remain. To test these hypotheses, the conversion was applied to three CNNs that share one architecture but differ in kernel parameterization (i.e., a discrete kernel defined in voxels and two continuous kernels defined in millimeters with spherical or cubic support) and to nnU-Net. The effectiveness of this method was evaluated through component ablations and external validation in two independent multicenter brain tumor MRI cohorts, and controlled sampling simulations were used to isolate image resampling and acquisition-related information loss. The developed conversion may serve as an alternative to isotropic resampling for deploying pretrained networks and provides a physical framework for understanding how trained CNNs depend on the voxel grid.

\section{Related Work}
\subsection{Image-based methods}
Image-based methods adapt the image to the network. Isotropic resampling is the simplest and most widely used form, and nnU-Net resamples each input to a planned isotropic spacing \cite{r5}. This configuration remains highly competitive for brain tumor segmentation on the BraTS benchmarks \cite{r6}, \cite{r18}. Reconstruction methods instead estimate the missing through-plane information (e.g., self-supervised super-resolution in SMORE \cite{r19} and synthetic 1-mm images in SynthSR \cite{r4}), and slice-to-volume reconstruction inverts the slice acquisition when several stacks of the same anatomy are available \cite{r25}, \cite{r26}. Because these methods change the image content and the voxel spacing in the same step, they cannot show how much of their benefit arises from correcting physical-scale mismatch. In contrast, the present work keeps the acquired image on its native grid and adapts the network to it.

\subsection{Network-based methods}
Network-based methods reduce the dependence of the network on the voxel spacing. Spacing-aware networks interpolate intermediate features to a fixed internal resolution \cite{r11} or generate convolutional parameters with hypernetworks conditioned on the spacing \cite{r12}. Dedicated architectures have been designed for anisotropic inputs \cite{r20}, and domain-randomized training exposes the network to simulated acquisitions of many resolutions \cite{r3}, \cite{r13}. Test-time adaptation instead optimizes the weights of a model for each patient \cite{r21}. Continuous convolutions \cite{r9}, \cite{r22} and neural operators \cite{r23}, \cite{r24} define the spatial operations in continuous coordinates. All of these methods require a dedicated architecture, new training, or weight optimization and therefore cannot be applied to networks that have already been trained. In contrast, the present work adapts the spatial operations of an existing pretrained network to the acquired grid while its learned parameters remain unchanged.

\subsection{Training-free scaling of pretrained networks}
Pretrained convolutional networks have also been executed at new scales without changing their weights. Inference-time changes of kernel stride, dilation, and size have improved off-the-shelf classification networks on natural images \cite{r33}, and interpolation of pretrained kernels has enabled image generation and classification beyond the training resolution \cite{r34}. These methods operate on 2-D natural images without a calibrated physical spacing. They were not designed for anisotropic 3-D grids or for the skip connections and normalization statistics of segmentation networks. The present work derives the physical scale of every spatial operation of a 3-D segmentation network from the voxel spacing stored with the image and reproduces the original network exactly on its training grid.

\subsection{Acquisition effects on quantitative measurements}
Tumor volume measured on serial MRI is used to assess treatment response \cite{r14}, automated segmentation provides these volumes without manual delineation \cite{r28}, and longitudinal frameworks incorporate serial scans into predictions of tumor growth \cite{r30}. Changes in slice thickness or head orientation have been reported to shift measured glioma volumes \cite{r15}, \cite{r16}, and this shift adds to the variability between repeated scans of the same patient \cite{r27}. Validation guidelines therefore recommend assessing measurement agreement separately from segmentation overlap \cite{r29}. Whether standardizing the voxel spacing makes the volumes predicted by pretrained deep networks comparable across protocols has not been examined. The present work addresses this question by varying only the slice spacing while the anatomy, the network, and the inference pipeline are held fixed.

\section{Methods}
\subsection{Physical-space conversion}
\begin{figure*}[t]
\centering
\includegraphics[width=0.82\textwidth]{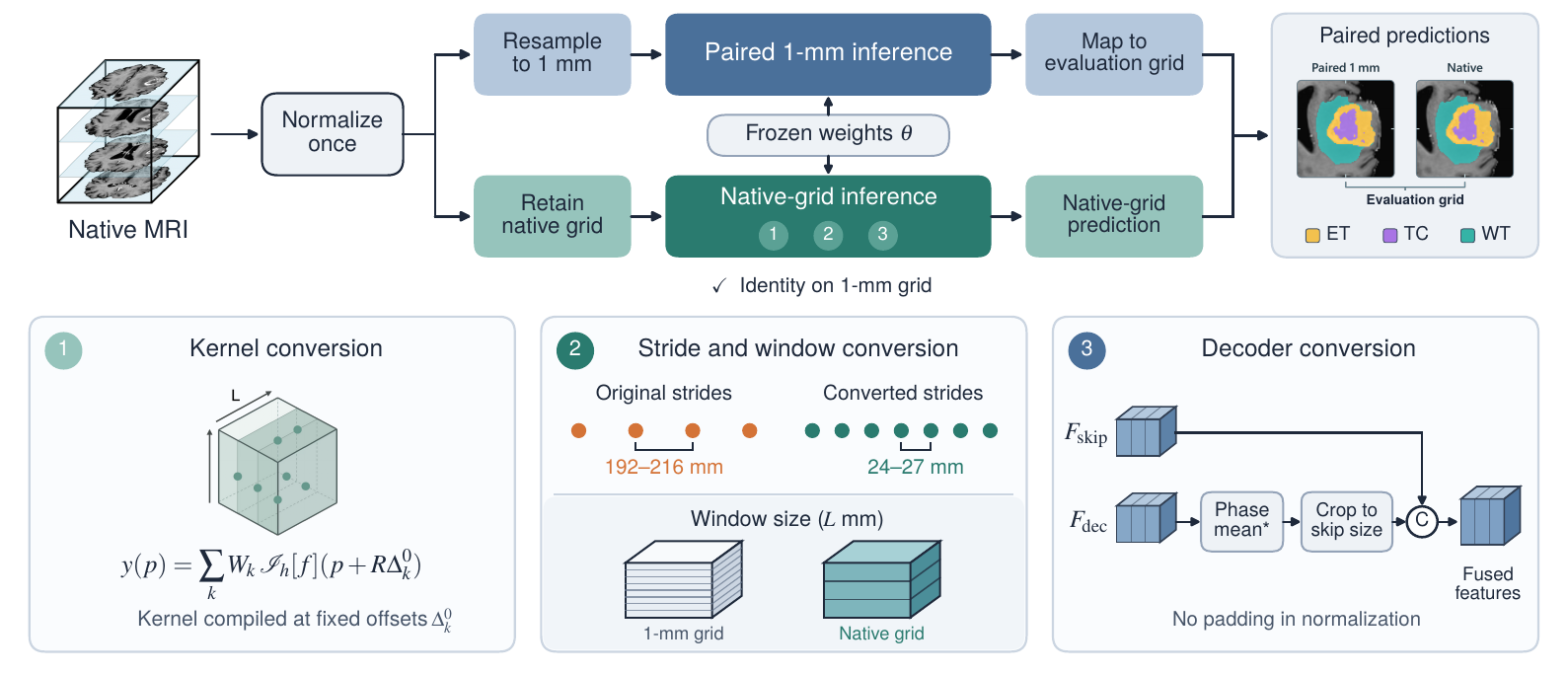}
\caption{Physical-space conversion. One normalized MRI volume enters native-grid inference and paired 1-mm inference with shared pretrained weights, and both predictions are mapped to the same evaluation grid. Card 1 shows kernel conversion. This conversion compiles fixed physical offsets into a discrete kernel on the native grid. Card 2 shows stride and window conversion, and card 3 shows decoder conversion. In nnU-Net (*), the two output phases of a transposed convolution are averaged when its stride is suppressed, and skip features enter only at fusion. Network depth is abbreviated in this schematic.}\label{fig:1}
\end{figure*}

Physical-space conversion is a training-free method that executes a convolutional segmentation network trained on the 1-mm grid directly on the native grid of a thick-slice (i.e., anisotropic with a coarse through-plane spacing) acquisition (Fig.~\ref{fig:1}). A voxel grid maps index $n$ to the physical coordinate $p=p_0+R\operatorname{diag}(h)n$, where $p_0$ is the origin, $R$ is the direction matrix, and $h$ is the spacing. Input volumes are first reordered to the training axis orientation by axis permutation and flips without interpolation, so $R$ captures only any remaining oblique tilt. The spatial operations of a convolutional network (i.e., kernel sampling, downsampling strides, sliding windows, and the alignment of decoder and skip features) are defined in voxels. Their physical extent therefore scales with $h$, and a network trained at the 1-mm spacing $h_0$ operates at a different physical scale when it is executed on a grid with spacing $h$. This change is referred to as physical-scale mismatch. For a pretrained network $F_{\theta,h_0}$, the conversion constructs a converted network $\widetilde F_{\theta,h}$ for the native spacing $h$ that satisfies three requirements.
\begin{enumerate}
\item The learned weights $\theta$ remain unchanged, so that any existing pretrained network can be converted without retraining.
\item Each spatial operation approximates its physical scale on the 1-mm grid.
\item The converted network reduces exactly to the original network on the 1-mm grid.
\end{enumerate}
The third requirement is expressed as
\begin{equation}
\begin{aligned}
\widetilde F_{\theta,h} &= \mathcal T_{h\leftarrow h_0}(F_{\theta,h_0}),\\
\widetilde F_{\theta,h_0}(x) &= F_{\theta,h_0}(x)
\end{aligned}
\end{equation}
for any volume $x$ on $h_0$. The conversion meets these requirements through three components, each of which addresses one group of spatial operations.
\begin{enumerate}
\item Kernel conversion compiles the pretrained filters onto the native grid.
\item Stride and window conversion adapts encoder strides and sliding windows to the native spacing.
\item Decoder conversion aligns decoder outputs with skip connections without padding.
\end{enumerate}

\subsubsection{Kernel conversion}
Kernel conversion restores the physical offsets at which each learned weight reads its input. For example, on a 6-mm grid, a weight with a through-plane offset of 1~mm evaluates the feature map at 1~mm rather than at the neighboring slice 6~mm away. Let $\Delta_k^0$ denote the local physical offsets of the kernel on the 1-mm grid and $W_{oi,k}$ the spatial weights from input channel $i$ to output channel $o$. On the native grid, the converted convolution evaluates
\begin{equation}
y_o(p)=b_o+\sum_i\sum_k W_{oi,k}\,
\mathcal I_h[f_i](p+R\Delta_k^0),
\end{equation}
where $f_i$ is the $i$th input feature map, $b_o$ is the bias, and $\mathcal I_h$ is zero-extended trilinear interpolation. Multiplying $\Delta_k^0$ by $R$ keeps the filter offsets aligned with the scan axes, as in paired 1-mm resampling, rather than rotating them into world coordinates. Continuous kernels are first expanded on the 1-mm basis $B^0$ via $W_{oi,k}=\sum_b\theta_{oi,b}B^0_{b,k}$ and then enter the same conversion as discrete kernels.

Because trilinear interpolation is linear and shift-invariant on a regular lattice, the interpolation weights $\alpha_{kj}(h)$ over native-grid neighbors $j$ fold exactly into a compiled discrete kernel before inference,
\begin{equation}
\overline W_{oi,j}(h)=\sum_k W_{oi,k}\alpha_{kj}(h),
\end{equation}
and inference therefore uses a discrete 3-D convolution without feature interpolation. At $h=h_0$, $\alpha_{kj}=\delta_{kj}$, and the original kernel is recovered. With $r_a=\max_k|\Delta^0_{k,a}|$, the compiled kernel spans $2\lceil r_a/h_a\rceil+1$ voxels along axis $a$.

\subsubsection{Stride and window conversion}
Stride and window conversion keeps the through-plane spacing of each encoder stage and the physical field of view of each sliding window close to those on the 1-mm grid. Only encoder stages with a through-plane stride of two are eligible for conversion. For the through-plane spacing $d_{\ell-1}$ entering stage $\ell$ and the output spacing $d_\ell^0$ of the same stage on the 1-mm grid, the converted stride is
\begin{equation}
s_\ell=\underset{\kappa\in\{1,2\}}{\arg\min}
\left|\log_2\frac{\kappa d_{\ell-1}}{d_\ell^0}\right|,\label{eq:stride}
\end{equation}
which yields the output spacing $d_\ell = s_\ell d_{\ell-1}$, with ties broken to $s_\ell=1$ to preserve through-plane resolution. Subsequent layers apply kernel conversion on the resulting grid. For a physical window size $L_a$ along axis $a$, the window size in voxels is
\begin{equation}
N_a(h)=\max\left(1,\left\lfloor L_a/h_a+1/2\right\rfloor\right),
\end{equation}
where $L_a$ equals the training-patch extent of the pretrained network ($128\times160\times112$~mm for the BraTS checkpoints).

\subsubsection{Decoder conversion}
Decoder conversion aligns each upsampled decoder feature map with its skip connection without padding the input window. Padding would otherwise be required whenever a converted window is not divisible by the total stride of the network. Decoders that resize features by interpolation (e.g., those of the in-house networks of this study) match the dimensions of the skip connection directly before pointwise projection. Decoders with learned, nonoverlapping transposed convolutions (e.g., that of nnU-Net) require two further steps. When an encoder stride is suppressed ($s_\ell=1$), the two interleaved through-plane output phases (i.e., even and odd slices) of the corresponding stride-two transposed convolution are averaged into a stride-one operator that preserves scale. Unsuppressed strides ($s_\ell=2$) retain both phases. Each decoder output is then cropped by zero or one voxel at the right edge of each axis to match its skip connection. No padded voxels therefore enter the statistics of instance normalization \cite{r10}, and the standard boundary handling of the convolutions is retained.

\subsection{Inference settings}
The proposed native-grid inference was compared with three comparison settings. All settings used identical pretrained weights and the same normalized input volume, and all predictions were mapped to the evaluation grid of each cohort before evaluation. Because every setting was applied to the same images, differences between the training and evaluation data (e.g., contrast, noise, preprocessing, and annotation protocols) were identical across settings.
\begin{enumerate}
\item Native-grid inference (i.e., inference on the native grid following physical-space conversion) was the proposed setting. It applied the converted network $\widetilde F_{\theta,h}$ to the normalized volume on its native grid.
\item Unconverted inference (i.e., direct inference on the native image grid) applied the original network $F_{\theta,h_0}$ directly to the native grid without conversion.
\item Paired 1-mm inference (i.e., conventional inference following isotropic resampling) served as the reference. It applied the original network to the same normalized volume after center-aligned trilinear resampling to 1~mm. This resampling interpolated the through-plane axis and also resampled the in-plane axes to 1~mm.
\item Standard 1-mm inference served as an additional reference for nnU-Net only and used the image resampling of the nnU-Net plan (i.e., third-order spline interpolation, or nearest-neighbor interpolation along the coarse axis when that axis was resampled separately).
\end{enumerate}
In every setting, sliding windows overlapped by 50\% and were fused with Gaussian importance weighting, and test-time mirroring was applied along all three axes. Differences in accuracy are reported as native-grid minus paired 1-mm inference in percentage points (pp). Runtime and peak GPU memory of the network phase (i.e., from the first sliding window to the fused prediction) were measured on an NVIDIA RTX 4080 GPU.

\subsection{Cohorts}
Four cohorts were used in this work (Table~\ref{tab:cohorts}). The labeled training release of the BraTS 2023 Adult Glioma (GLI) challenge \cite{r1}, \cite{r2} provides four MRI modalities (i.e., T1, T1ce, T2, and FLAIR) on 1-mm isotropic grids. These data were divided by patient into an internal training set and an internal validation set. This split differs from the hidden partitions of the challenge. Segmentation was evaluated for three nested tumor regions (i.e., enhancing tumor [ET], tumor core [TC], and whole tumor [WT]). The external multicenter MOTUM cohort (v2.2) \cite{r7} comprised 29 patients with glioma scanned with an in-plane spacing of 0.449--0.938~mm and a through-plane spacing of 6.00--6.75~mm. Because MOTUM provides contours of enhancement and FLAIR abnormality but no tumor-core contour, ET and WT were evaluated on this cohort. The external OpenNeuro ds007045 cohort (v2.0.1) \cite{r17} provided 362 preoperative patients with glioblastoma from eight hospitals after one patient with an all-zero native T1 was excluded. Their native T2 spacing was 0.225--1.000~mm in-plane and 0.488--7.500~mm through-plane. Seventeen of these patients had been flagged for quality control before inference (14 for partial T1 signal loss and low correlation, two for incomplete label coverage, and one for low T2 correlation and incomplete brain coverage). This secondary analysis used only previously released MRI datasets and did not involve new participant recruitment, imaging, or intervention; no additional ethics review was required.

\begin{table}[!t]
\caption{Cohorts, slice spacing, and analysis roles}\label{tab:cohorts}
\centering\footnotesize\setlength{\tabcolsep}{2.5pt}
\begin{tabular}{lccp{.27\columnwidth}}
\toprule Cohort & Scans/Pat. & Spacing (mm) & Role \\ \midrule
BraTS internal training & 900/816 & 1.00 & Training \\
BraTS internal validation & 100/90 & 1.00 & Simulation \& reproducibility \\
MOTUM & 29/29 & 6.00--6.75 & Ablation \& accuracy \\
ds007045 & 362/362 & 0.488--7.500 & Accuracy \& agreement \\
\bottomrule
\end{tabular}
\begin{minipage}{.99\columnwidth}\footnotesize\vspace{3pt}
Spacing lists the through-plane slice spacing. In ds007045, 316 of 362 scans have a spacing of at least 3~mm.
\end{minipage}
\end{table}

\subsection{Preprocessing}
MOTUM provides the four modalities on the grid of its preprocessed T1 image, and these images were used as released. For ds007045, SimpleITK registered each native modality to its same-patient MNI152 derivative using Mattes mutual information (selecting rigid or affine transforms by image correlation) and aligned T1, T1ce, and FLAIR to the unresampled native T2 grid. Expert labels released in Montreal Neurological Institute (MNI) space were mapped to native T2 by nearest-neighbor interpolation and used only for evaluation. External inputs were cropped to the image content and Z-scored for each modality within a brain support mask. Predictions were evaluated on the released T1 grid for MOTUM and on the native T2 grid for ds007045, and BraTS predictions were evaluated at the 1-mm label coordinates.

\subsection{Pretrained networks}
Four segmentation networks were used. Three in-house networks shared one U-Net architecture with six encoder stages of 32/64/128/256/320/320 channels and 22 spatial layers. This architecture used instance normalization with Leaky ReLU activations and concatenative skip connections at five matching resolutions. The three in-house networks differed only in the parameterization of their convolution kernels.
\begin{enumerate}
\item Discrete used an ordinary $3\times3\times3$ convolution with 27 offsets on the 1-mm grid.
\item Continuous-S followed 3-D radial and solid-harmonic continuous convolutions \cite{r9}. It combined three radial functions with nine low-order solid harmonics within a compact spherical envelope. This combination yielded $3\times9=27$ basis functions and matched the parameter count of a $3\times3\times3$ kernel.
\item Continuous-C replaced the spherical envelope of Continuous-S with a separable cubic window on the same basis.
\end{enumerate}
Discrete therefore defined its kernel in voxels, whereas Continuous-S and Continuous-C defined their continuous kernels in millimeters. The first-layer support radius of Continuous-S and Continuous-C was set to 2.5~mm, and deeper layers used the radii and basis normalization learned during training. The fourth network was nnU-Net v2.8.1 \cite{r5}. It was trained with the official implementation in its \texttt{3d\_fullres} configuration rather than obtained as released weights and uses a six-stage PlainConvUNet.

All four networks were trained from scratch on the 900 BraTS training scans on the 1-mm grid ($128\times160\times112$-voxel patches, batch size 2, 250 iterations per epoch for 1,000 epochs, binary cross-entropy plus soft Dice loss with deep supervision, Nesterov SGD with initial learning rate 0.01, momentum 0.99, weight decay $3\times10^{-5}$, polynomial decay 0.9, and standard nnU-Net augmentations). The final checkpoint was used without ensembling, with a 0.5 probability threshold.

\subsection{Experiments}
\subsubsection{Physical-space conversion on MOTUM}
The accuracy of physical-space conversion and the contribution of each of its components were assessed on MOTUM. The three in-house networks and nnU-Net were evaluated with native-grid and paired 1-mm inference, and nnU-Net was additionally evaluated with standard 1-mm inference. The three in-house networks were also evaluated with unconverted inference. Accuracy on this cohort was summarized by the mean of the ET and WT Dice (i.e., mean ET/WT Dice). The identity of converted and original networks on the 1-mm grid was checked under full sliding-window inference. Three ablations isolated the contribution of each conversion component.
\begin{enumerate}
\item A $2\times2$ factorial design crossed original and converted through-plane strides with original and converted windows, with kernel conversion applied in all four conditions. Marginal effects averaged the patient-paired gains in mean ET/WT Dice over both levels of the other factor. The stride share was defined as the marginal stride effect divided by the difference in mean ET/WT Dice between native-grid and paired 1-mm inference that remained after kernel conversion.
\item Kernel conversion was removed from an otherwise fully converted Discrete network, so that the same pretrained weights were applied at native voxel offsets.
\item nnU-Net was evaluated with and without decoder conversion.
\end{enumerate}
Continuous-C served as a control for kernel shape in these ablations and was not evaluated on the external ds007045 cohort.

\subsubsection{External validation on ds007045}
The transfer of the conversion to an external multicenter cohort was assessed on ds007045 with two in-house networks (i.e., Discrete and Continuous-S) and nnU-Net. Each network was evaluated with native-grid inference on native T2 and with paired 1-mm inference, and nnU-Net was additionally evaluated with standard 1-mm inference. This design yielded 2,534 predictions ($7\times362$). The inputs consisted of image intensities and affine geometry without slice-profile metadata. Accuracy was evaluated against the reference segmentation, and agreement was evaluated between native-grid and paired 1-mm predictions of each scan. Because both settings corrected physical-scale mismatch, this agreement measured the effect of image resampling on clinical data, including the downsampling of in-plane spacings finer than 1~mm. A sensitivity analysis repeated the accuracy comparison after excluding the 17 patients with quality-control flags.

\subsubsection{Image resampling and acquisition-related information loss}
Image resampling and acquisition-related information loss were each isolated by simulation on the 100 scans of the internal BraTS validation set (90 patients). Thick-slice acquisitions were simulated by integrating a normalized slice profile $\psi_t$ ($\int_{-\infty}^{\infty}\psi_t(u)\,du=1$) against the piecewise-linear reconstruction $I_{\mathrm{ref}}$ of each 1-mm volume along the through-plane axis $e_z$,
\begin{equation}
\begin{aligned}
I_{h_z,t}[n] &= \int_{-\infty}^{\infty} \psi_t(u)\,I_{\mathrm{ref}}(x_n+u e_z)\,du,\\
x_{n+1}-x_n &= h_z e_z,
\end{aligned}
\end{equation}
where $x_n$ is the $n$th slice center and $h_z$ is the slice spacing. Slice thickness $t$ denotes the full width at half maximum (FWHM) of the Gaussian profile, and the integral was evaluated analytically. Two experiments were performed with a 2-mm Gaussian slice profile. Because the BraTS volumes have a 1-mm in-plane spacing, both experiments changed only the through-plane sampling. The in-plane downsampling of isotropic resampling was therefore present only on the external cohorts.
\begin{enumerate}
\item The resampling experiment segmented the simulated 6-mm acquisition with native-grid inference and with paired 1-mm inference for Discrete and Continuous-S. nnU-Net was evaluated with paired 1-mm inference only and served as a reference for execution on the 1-mm grid. The resampling effect was estimated as the difference in predicted volume between native-grid and paired 1-mm inference on the same acquisition. Predicted volumes and segmentation accuracy on the 6-mm acquisition were also compared with those on the clean 1-mm input.
\item The acquisition experiment changed only the slice spacing (i.e., 2 versus 6~mm) and segmented both acquisitions with paired 1-mm inference under identical inference settings for all three networks. Reproducibility was evaluated between the predictions of the two acquisitions. Paired 1-mm inference was used because isotropic resampling also corrects physical-scale mismatch, so that this experiment tests whether standardizing the voxel spacing makes predicted volumes comparable across slice spacings.
\end{enumerate}
All differences in predicted volume are reported as the coarser minus the finer acquisition.

\subsection{Evaluation metrics}
Segmentation accuracy was evaluated against the reference segmentation with four metrics (i.e., Dice, recall, precision, and 95th-percentile Hausdorff distance [HD95]) following biomedical validation recommendations \cite{r29}. HD95 was computed in millimeters from the pooled bidirectional distances between six-connected surfaces and averaged over the $n_f$ cases with a finite distance. Cases with an empty mask were counted separately, and all patients contributed to the overlap and volume summaries.

Agreement compared native-grid and paired 1-mm predictions of the same scan. Reproducibility compared predictions of the same anatomy acquired at different slice spacings. Both were quantified with volume and spatial metrics. Volumes were expressed in milliliters, and the difference between two volumes was summarized by the symmetric absolute volume difference
\begin{equation}
\operatorname{sAVD}(V_a,V_b)=
\frac{2|V_a-V_b|}{V_a+V_b}\times100\%,
\end{equation}
which was defined as $0\%$ when $V_a=V_b=0$. Volume agreement was further described by the absolute-agreement intraclass correlation coefficient (ICC(A,1)) \cite{r31} and by the Bland--Altman bias and limits of agreement \cite{r32}. Spatial agreement between two predictions was measured by the prediction Dice and by two surface distances (i.e., the average symmetric surface distance [ASSD] over pooled surface points and the boundary HD95). The boundary HD95 was taken as the larger of the two directional 95th-percentile distances. This definition differs from the pooled HD95 used for segmentation accuracy.

\subsection{Statistical analysis}
All summaries were computed as patient-level means, and repeated BraTS scans of the same patient were averaged before averaging across patients. Paired 95\% confidence intervals (CIs) were obtained by patient-level bootstrap resampling. The scans of each patient were resampled together. Boundary metrics were restricted to pairs that were measurable in both conditions. The acquisition experiment used 2,000 bootstrap draws, and all other comparisons used 10,000 draws. Bland--Altman 95\% limits of agreement (LoA) were computed as the mean difference $\pm1.96$ standard deviations of the patient-level differences. Conversion code and evaluation scripts will be released upon acceptance.

\section{Results}
\subsection{Physical-space conversion on MOTUM}
On the 1-mm grid, the converted networks reproduced the original networks' logits exactly in the full sliding-window checks. On the 29 MOTUM scans, the mean ET/WT Dice of native-grid inference was within 0.75~pp of that of paired 1-mm inference for the three in-house networks and 1.57~pp lower for nnU-Net (Table~\ref{tab:external}). Native-grid inference reduced the network-phase runtime of nnU-Net from 14.40 to 3.85~s and its peak GPU memory from 1,577 to 626~MiB.

\begin{figure*}[t]
\centering
\includegraphics[width=0.92\textwidth]{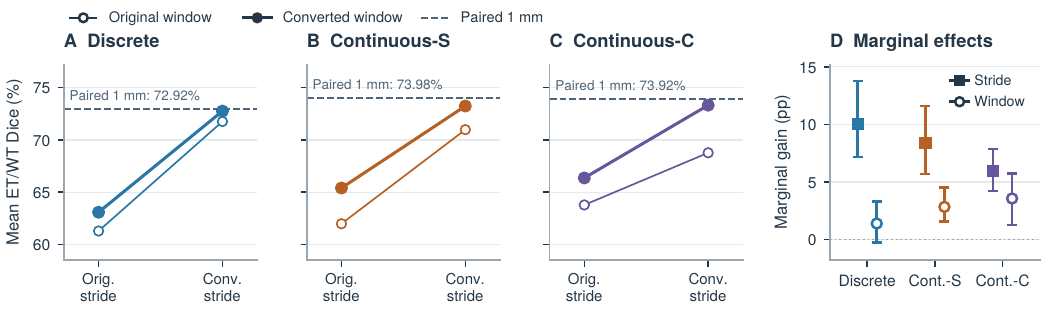}
\caption{Stride and window conversion on 29 MOTUM patients. (A--C) Native-grid Dice (averaged equally over ET and WT) in a $2\times2$ factorial design crossing original versus converted through-plane strides with original (open markers) versus converted (filled markers) windows, with kernel conversion applied in all four conditions. Dashed horizontal lines mark paired 1-mm inference of each model. (D) Marginal Dice gains (pp) with patient-level 95\% bootstrap confidence intervals (10,000 draws). Cont.-S and Cont.-C abbreviate Continuous-S and Continuous-C.}\label{fig:2}
\end{figure*}

\begin{figure*}[t]
\centering
\includegraphics[width=0.67\textwidth]{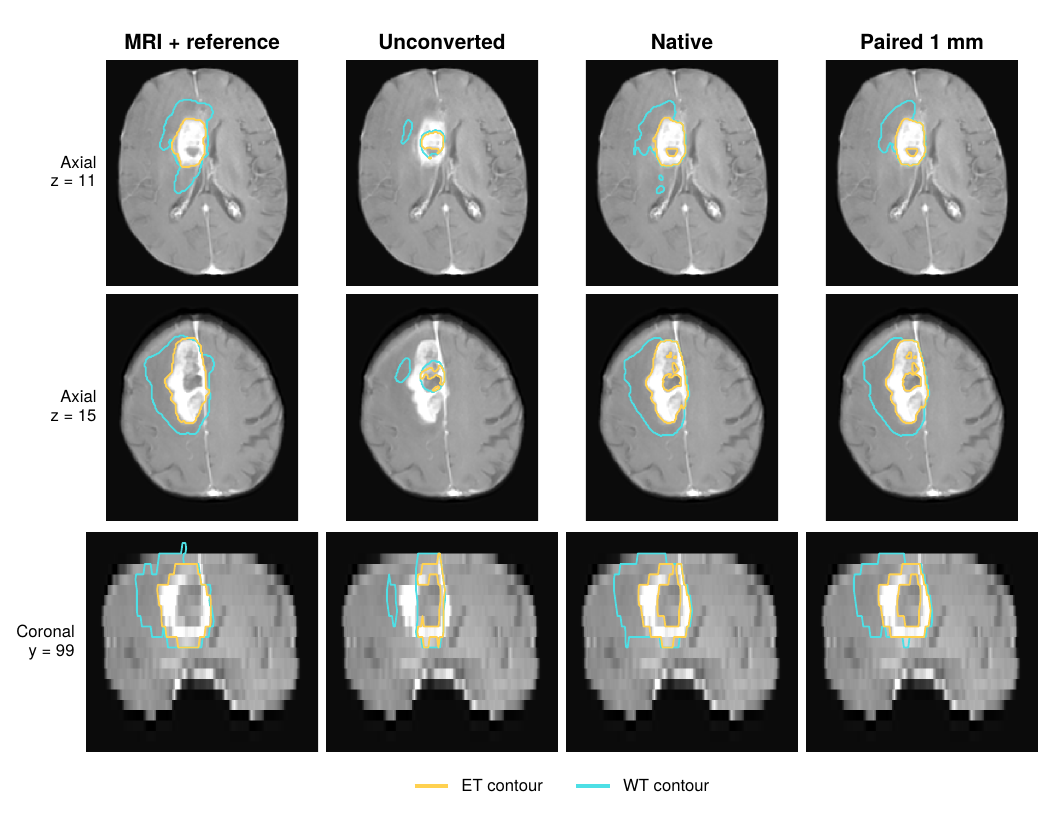}
\caption{Representative thick-slice MOTUM scan segmented by the pretrained Discrete network. Contours are shown on the native T1ce image with zero-based native indices. The coronal view is an oblique reformat of the acquired stack. Unconverted inference on the native grid collapses the ET and WT contours, whereas native-grid inference after physical-space conversion recovers both regions and closely matches paired 1-mm inference.}\label{fig:3}
\end{figure*}

With unconverted inference, the ET Dice of the three in-house networks was at most 24.32\%, compared with 61.11\%--63.61\% with paired 1-mm inference, and empty ET predictions occurred in 13 to 29 of the 29 scans (Table~\ref{tab:external}). Kernel conversion alone increased the ET Dice to 51.68\%--53.12\%, but the mean ET/WT Dice remained 10.14--11.99~pp below that of paired 1-mm inference. With kernel conversion applied, stride conversion increased the mean ET/WT Dice by 5.97--10.06~pp, whereas window conversion increased it by 1.39--3.57~pp (Fig.~\ref{fig:2}). The stride share ranged from 58.9\% for Continuous-C (95\% CI, 44.6\%--75.9\%) to 86.6\% for Discrete. Stride conversion reduced the through-plane spacing of the deepest encoder stage from 192--216 to 24--27~mm. Removing kernel conversion from an otherwise converted Discrete network decreased the mean ET/WT Dice from 72.75\% to 70.81\% (difference, 1.94~pp, with a 95\% CI of 0.80--3.17). For nnU-Net, divisibility padding added 15.2\% voxels on average and perturbed instance-normalization statistics; decoder conversion removed this padding, increasing native WT Dice by 1.48~pp (95\% CI, 0.81--2.54) and cutting WT false-positive volume from 43.0 to 34.6~mL and HD95 from 11.38 to 10.79~mm. In a representative scan, unconverted inference lost the ET and WT contours, whereas the native-grid contours of Discrete closely matched those of paired 1-mm inference (Fig.~\ref{fig:3}).

\begin{table}[!t]
\caption{Segmentation accuracy of pretrained networks on MOTUM ($n=29$)}\label{tab:external}
\centering\footnotesize\setlength{\tabcolsep}{1.5pt}
\begin{tabular}{llrrrrrr}
\toprule Model / inference & ROI & Dice & Rec. & HD95 & Miss & Mean & $\Delta$ \\ \midrule
Discrete, no kernel conv. & ET & 59.59 & 57.85 & 14.84 & 2 & 70.81 & $-2.11$ \\
 & WT & 82.03 & 83.37 & 10.22 & 0 & & \\
\addlinespace[1pt]
Discrete, native & ET & 61.23 & 56.87 & 15.50 & 1 & 72.75 & $-0.17$ \\
 & WT & 84.27 & 87.02 & 9.28 & 0 & & \\
\addlinespace[1pt]
Discrete, paired 1 mm & ET & 61.11 & 56.13 & 13.01 & 2 & 72.92 & --- \\
 & WT & 84.73 & 85.65 & 9.17 & 0 & & \\
\addlinespace[1pt]
Cont.-S, native & ET & 63.29 & 60.28 & 12.25 & 2 & 73.23 & $-0.75$ \\
 & WT & 83.17 & 90.51 & 10.00 & 0 & & \\
\addlinespace[1pt]
Cont.-S, paired 1 mm & ET & 63.12 & 58.97 & 14.27 & 1 & 73.98 & --- \\
 & WT & 84.84 & 89.35 & 9.57 & 0 & & \\
\addlinespace[1pt]
Cont.-C, native & ET & 63.62 & 58.88 & 15.41 & 0 & 73.32 & $-0.61$ \\
 & WT & 83.01 & 91.47 & 10.75 & 0 & & \\
\addlinespace[1pt]
Cont.-C, paired 1 mm & ET & 63.61 & 58.32 & 14.89 & 0 & 73.92 & --- \\
 & WT & 84.24 & 89.69 & 10.17 & 0 & & \\
\addlinespace[1pt]
nnU-Net, no decoder conv. & ET & 61.62 & 58.46 & 14.92 & 0 & 70.90 & $-2.33$ \\
 & WT & 80.18 & 93.37 & 11.38 & 0 & & \\
\addlinespace[1pt]
nnU-Net, native & ET & 61.66 & 58.40 & 15.54 & 0 & 71.66 & $-1.57$ \\
 & WT & 81.66 & 92.59 & 10.79 & 0 & & \\
\addlinespace[1pt]
nnU-Net, paired 1 mm & ET & 62.44 & 58.76 & 15.08 & 0 & 73.23 & --- \\
 & WT & 84.03 & 91.07 & 10.10 & 0 & & \\
\addlinespace[1pt]
nnU-Net, standard 1 mm & ET & 62.34 & 57.79 & 15.45 & 0 & 74.12 & --- \\
 & WT & 85.90 & 88.72 & 8.84 & 0 & & \\
\bottomrule
\end{tabular}
\begin{minipage}{.99\columnwidth}\footnotesize\vspace{3pt}
Dice/Rec.: \%; HD95: mm (finite cases, $n_f = 29 - \text{Miss}$); $\Delta$: native minus paired 1 mm Mean Dice (pp). ET/WT use enhancing/FLAIR contours; factorial window/stride ablations appear in Fig.~\ref{fig:2}. No kernel conv.\ keeps native voxel offsets with converted strides, windows, and decoder; no decoder conv.\ pads windows to a stride-divisible size. Unconverted ET Dice: 24.32\% (Discrete), 1.57\% (Cont.-S), 0.00\% (Cont.-C). Standard 1 mm uses the official nnU-Net preprocessing; $\Delta$ is computed against paired 1 mm.
 Cont.-S and Cont.-C abbreviate Continuous-S and Continuous-C.
\end{minipage}
\end{table}

\subsection{External validation on ds007045}
On the 362 ds007045 patients, the mean Dice of native-grid inference was 1.44--2.52~pp lower than that of paired 1-mm inference across the three evaluated networks, and the 95\% CIs of all nine regional differences were below zero (Table~\ref{tab:dsaccuracy}). For WT, the recall of native-grid inference (94.60\%--95.54\%) was comparable to that of paired 1-mm inference (95.03\%--95.11\%), whereas its precision was 3.26--3.67~pp lower. Excluding the 17 scans with quality-control flags changed these differences by at most 0.11~pp.

\begin{table}[!t]
\caption{Segmentation accuracy on ds007045 ($n=362$)}\label{tab:dsaccuracy}
\centering\footnotesize\setlength{\tabcolsep}{1.3pt}
\begin{tabular*}{.99\columnwidth}{@{\extracolsep{\fill}}llrrrrrrr@{}}
\toprule Model / inference & ROI & Dice & Rec. & Prec. & HD95 & Miss & Mean & $\Delta$ \\ \midrule
Discrete, native & ET & 83.88 & 83.75 & 85.73 & 2.97 & 2 & 86.65 & $-1.44$ \\
 & TC & 87.10 & 89.47 & 86.88 & 4.32 & 0 & & \\
 & WT & 88.98 & 95.54 & 84.46 & 6.19 & 0 & & \\
\addlinespace[1pt]
Discrete, paired 1 mm & ET & 84.85 & 83.22 & 88.14 & 2.76 & 1 & 88.09 & --- \\
 & TC & 88.72 & 89.20 & 89.96 & 3.73 & 0 & & \\
 & WT & 90.71 & 95.11 & 87.76 & 5.06 & 0 & & \\
\addlinespace[1pt]
Cont.-S, native & ET & 83.57 & 82.86 & 86.40 & 3.22 & 0 & 86.36 & $-1.55$ \\
 & TC & 86.67 & 89.36 & 86.35 & 4.33 & 0 & & \\
 & WT & 88.85 & 95.45 & 84.23 & 6.19 & 0 & & \\
\addlinespace[1pt]
Cont.-S, paired 1 mm & ET & 84.70 & 83.05 & 88.09 & 2.71 & 1 & 87.92 & --- \\
 & TC & 88.28 & 89.27 & 89.37 & 3.70 & 0 & & \\
 & WT & 90.77 & 95.03 & 87.90 & 5.13 & 0 & & \\
\addlinespace[1pt]
nnU-Net, native & ET & 82.13 & 81.86 & 84.42 & 3.64 & 1 & 85.07 & $-2.52$ \\
 & TC & 85.29 & 87.29 & 86.02 & 5.49 & 0 & & \\
 & WT & 87.78 & 94.60 & 83.14 & 7.06 & 0 & & \\
\addlinespace[1pt]
nnU-Net, paired 1 mm & ET & 84.59 & 83.82 & 86.98 & 3.33 & 1 & 87.58 & --- \\
 & TC & 88.11 & 89.70 & 88.67 & 4.02 & 0 & & \\
 & WT & 90.05 & 95.10 & 86.40 & 5.55 & 2 & & \\
\addlinespace[1pt]
nnU-Net, standard 1 mm & ET & 84.10 & 82.14 & 88.17 & 3.33 & 0 & 87.78 & --- \\
 & TC & 87.97 & 88.41 & 89.58 & 3.91 & 0 & & \\
 & WT & 91.27 & 93.66 & 89.93 & 4.89 & 1 & & \\
\bottomrule
\end{tabular*}\par
\begin{minipage}{.99\columnwidth}\footnotesize\vspace{3pt}
Dice/Rec./Prec.: \%; HD95: mm; $\Delta$: native minus paired 1 mm Mean Dice (pp). Evaluated on native T2 grid. Finite HD95 uses $n_f=355$--358 (ET), 352--355 (TC), and 360--362 (WT). Miss counts nonempty targets with empty predictions (ET/TC targets empty in 14/13 patients).
 Cont.-S and Cont.-C abbreviate Continuous-S and Continuous-C.
\end{minipage}
\end{table}

The volume ICC between native-grid and paired 1-mm predictions was at least 0.9949 for all regions and networks (Table~\ref{tab:dsconsistency}). The predicted WT volume of native-grid inference exceeded that of paired 1-mm inference by 3.29--4.58~mL on average, and the WT boundary HD95 between the two predictions was 1.75--3.30~mm.

\begin{table}[!t]
\caption{Agreement between native and paired predictions on ds007045 ($n=362$)}\label{tab:dsconsistency}
\centering\footnotesize\setlength{\tabcolsep}{2.0pt}
\begin{tabular*}{.99\columnwidth}{@{\extracolsep{\fill}}llrrrrrr@{}}
\toprule Model & ROI & Dice & ICC & Bias & ASSD & HD95 & Empty \\ \midrule
Discrete & ET & 93.66 & 0.9977 & $+0.76$ & 0.22 & 1.02 & 2 \\
 & TC & 95.14 & 0.9979 & $+1.02$ & 0.44 & 2.04 & 0 \\
 & WT & 96.58 & 0.9966 & $+3.92$ & 0.25 & 1.75 & 0 \\
\addlinespace[1pt]
Cont.-S & ET & 93.58 & 0.9985 & $+0.57$ & 0.19 & 1.08 & 3 \\
 & TC & 94.50 & 0.9979 & $+1.01$ & 0.29 & 1.89 & 2 \\
 & WT & 96.10 & 0.9955 & $+4.58$ & 0.29 & 2.03 & 0 \\
\addlinespace[1pt]
nnU-Net & ET & 90.21 & 0.9949 & $+0.41$ & 0.50 & 2.12 & 4 \\
 & TC & 92.67 & 0.9965 & $+0.41$ & 0.72 & 3.83 & 3 \\
 & WT & 95.34 & 0.9966 & $+3.29$ & 0.38 & 3.30 & 2 \\
\bottomrule
\end{tabular*}\par
\begin{minipage}{.99\columnwidth}\footnotesize\vspace{3pt}
Native versus paired 1-mm predictions. Prediction Dice: \%; Bias: mL (native minus paired); ASSD/HD95: mm. Empty lists single-empty disagreement ($n_f = 362 - \text{Empty}$). Both-empty ET/TC/WT counts are 10/4/0 (Discrete), 7/3/0 (Cont.-S), and 9/4/0 (nnU-Net).
 Cont.-S and Cont.-C abbreviate Continuous-S and Continuous-C.
\end{minipage}
\end{table}

\subsection{Image resampling and acquisition-related information loss}
\begin{figure*}[t]
\centering
\includegraphics[width=0.90\textwidth]{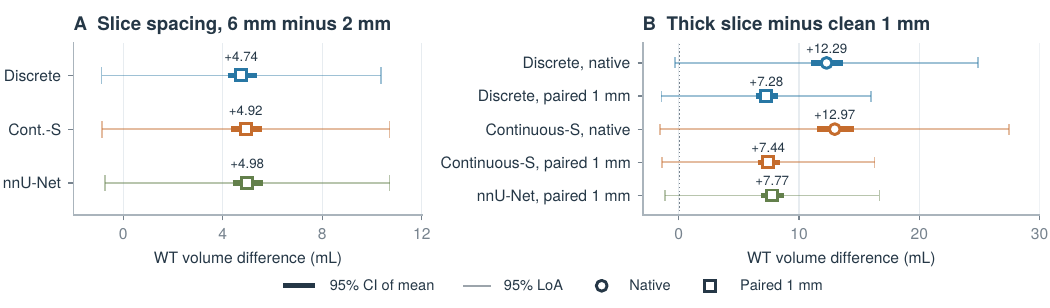}
\caption{Differences in predicted WT volume of pretrained networks on 90 BraTS validation patients, shown as the coarser minus the finer acquisition. (A) 6-mm minus 2-mm slice spacing at a fixed 2-mm Gaussian profile with paired 1-mm inference. (B) Simulated thick-slice acquisition (6-mm spacing, 2-mm Gaussian profile) minus the clean 1-mm input with native-grid and paired 1-mm inference. This comparison changes slice spacing and slice profile together. Markers show mean differences, thick bars their patient-level bootstrap 95\% CIs (2,000 draws in A and 10,000 in B), and thin bars the 95\% limits of agreement (LoA). Cont.-S and Cont.-C abbreviate Continuous-S and Continuous-C.}\label{fig:4}
\end{figure*}

On the simulated 6-mm acquisition, the mean Dice over ET, TC, and WT with paired 1-mm inference was 84.97\%--85.17\%, compared with 90.92\%--91.03\% on the clean 1-mm input. Relative to the clean 1-mm input, the 6-mm acquisition increased the predicted WT volume by 7.28--7.77~mL with paired 1-mm inference and by 12.29--12.97~mL with native-grid inference of Discrete and Continuous-S (Fig.~\ref{fig:4}B). On this acquisition, the predicted WT volume of native-grid inference was 5.01 and 5.53~mL larger than that of paired 1-mm inference for Discrete and Continuous-S, respectively, and its WT Dice against the reference segmentation was 2.21--2.55~pp lower. Thus, of the 12.29--12.97~mL total WT volume increase relative to the clean 1-mm input, roughly 60\% (7.28--7.44~mL) arose from acquisition-related information loss that persisted after 1-mm resampling, whereas the remaining 40\% (5.01--5.53~mL) reflected the difference between native-grid execution and 1-mm resampling on the same thick-slice scan.

At a fixed 2-mm Gaussian slice profile, the predicted WT volume with paired 1-mm inference was 4.74--4.98~mL larger at 6-mm than at 2-mm slice spacing across the three networks (Table~\ref{tab:acq} and Fig.~\ref{fig:4}A). This difference corresponded to about 5\% of the mean WT volume of 96~mL, and its 95\% CI excluded zero for every network. The WT volume ICC between the two acquisitions was 0.9947--0.9950, and the WT Dice between their predictions was 95.52\%--95.68\%. The 95\% LoA of the volume difference spanned approximately 11~mL. The predicted ET and TC volumes also increased at 6-mm spacing by 1.54--1.72~mL and 1.71--1.78~mL, respectively.

\begin{table}[!t]
\caption{WT agreement of pretrained networks between 6-mm and 2-mm slice spacing ($n=90$)}\label{tab:acq}
\centering\footnotesize\setlength{\tabcolsep}{1.6pt}
\begin{tabular*}{.99\columnwidth}{@{\extracolsep{\fill}}lrrrrrr@{}}
\toprule Model & Bias [95\% CI] & 95\% LoA & sAVD & ICC & Dice & HD95 \\ \midrule
Discrete & $+4.74$ [4.19, 5.37] & $-0.87$, 10.36 & 5.54 & 0.9950 & 95.68 & 2.21 \\
Cont.-S & $+4.92$ [4.34, 5.59] & $-0.86$, 10.70 & 5.99 & 0.9947 & 95.63 & 2.20 \\
nnU-Net & $+4.98$ [4.39, 5.62] & $-0.74$, 10.70 & 6.06 & 0.9947 & 95.52 & 1.96 \\
\bottomrule
\end{tabular*}\par
\begin{minipage}{.99\columnwidth}\footnotesize\vspace{3pt}
Paired 1-mm inference of the same pretrained network on acquisitions with a fixed 2-mm Gaussian profile. Bias and LoA: mL (6-mm minus 2-mm spacing); sAVD and prediction Dice: \%; HD95: boundary HD95 between the two predictions (mm). Mean ET and TC biases were $+1.54$ to $+1.72$~mL and $+1.71$ to $+1.78$~mL.
 Cont.-S and Cont.-C abbreviate Continuous-S and Continuous-C.
\end{minipage}
\end{table}

\section{Discussion}
In this study, we developed a training-free physical-space conversion that executes existing pretrained 3-D segmentation networks directly on the native grid of thick-slice brain MRI. Without retraining and without resampling the acquired image, the conversion recovered most of the accuracy of isotropic resampling on a controlled thick-slice cohort and on an external multicenter cohort. This recovery was obtained for a discrete kernel and two continuous kernels defined in millimeters as well as for nnU-Net. Because the conversion changes only the physical scale at which a network is executed, it also separated the effects that conventional resampling combines, with every comparison made on the same scans. Most of the accuracy recovered by resampling arose from restoring the physical scale of the network. Resampling additionally changed the prediction beyond restoring the physical scale, and acquisition-related information loss imposed a limit that neither resampling nor conversion can remove.

Each component of the conversion was required, because the physical scale of a network is embedded throughout its spatial hierarchy. Kernel conversion restores the physical offsets at which each pretrained weight reads the image, and because the interpolation is folded into a compiled kernel, inference remains a discrete convolution with unchanged weights. Kernel conversion alone was insufficient. Each through-plane downsampling doubles the physical distance between adjacent feature planes, so that a coarse slice spacing is compounded at every stage of the encoder. Stride conversion therefore accounted for most of the remaining accuracy, and window conversion restored the physical field of view over which context is aggregated. For networks with learned upsampling such as nnU-Net, decoder conversion was also required, because padding a window to a size divisible by the total stride changes the statistics of instance normalization \cite{r10}. Previous methods for variable voxel spacing in medical images require dedicated architectures or training \cite{r9}, \cite{r11}, \cite{r12}, \cite{r22}, \cite{r23}, \cite{r24}, and training-free rescaling of pretrained networks has so far been limited to 2-D natural images \cite{r33}, \cite{r34}. To our knowledge, physical-space conversion is the first method that converts the full spatial hierarchy of existing pretrained 3-D medical segmentation networks, including nnU-Net, to anisotropic native grids without retraining while reproducing the original network exactly on its training grid. It thereby makes isotropic resampling an option rather than a requirement and preserves the full in-plane resolution of the acquired image. On the thick-slice MOTUM scans, native-grid execution also reduced the runtime and memory of nnU-Net, whereas on ds007045 the median native-to-paired runtime ratio was $4.36\times$ overall ($13.58\times$ slower at $<0.40$~mm in-plane spacing, $n=21$, vs.\ $0.99\times$ at $\ge 0.75$~mm, $n=13$) because fine in-plane spacing widened the compiled kernels.

Defining a kernel in millimeters did not by itself preserve through-plane context: when slice spacing exceeded the kernel radius, neighboring slice centers lay outside its support. On MOTUM, correcting local readout alone left mean ET/WT Dice 10--12 percentage points below paired 1-mm inference across the three matched networks. Adapting strides and sliding windows narrowed this gap without changing the weights or the acquired intensities. Much of the accuracy loss therefore arose from how the networks sampled and aggregated the available signal across scales. Voxel spacing should guide how a pretrained network operates, not just how its input is resampled.

Restoring the physical scale explains most, but not all, of the effect of isotropic resampling, because resampling also changes the image presented to the network. On the same simulated 6-mm acquisition, native-grid inference predicted WT volumes about 5~mL larger than paired 1-mm inference, and on ds007045 its WT precision was lower while its recall was preserved. A coarse native voxel at a diffuse edema margin contains both edema and normal tissue and tends to be included in the prediction, whereas trilinear resampling distributes the measured intensities over a finer grid before the network is applied. Part of this difference may also reflect residual physical-scale mismatch, because strides chosen from $\{1,2\}$ in \eqref{eq:stride} only approximate the 1-mm feature hierarchy. Acquisition-related information loss differs from both factors in that it arises from information that was never measured. Relative to the clean 1-mm input, the simulated 6-mm acquisition reduced the mean Dice by about 6~pp even after resampling. With the anatomy, the network, and the slice profile held fixed, increasing the slice spacing from 2 to 6~mm also increased the predicted WT volume by about 5\% for all three networks. Standardizing the voxel spacing therefore restores the physical scale of the network but not the information that the acquisition did not record. The volume ICC did not reveal this limit, because the variation in tumor volume between patients was large relative to the shift \cite{r31}, whereas the Bland--Altman bias did \cite{r32}. Although acquisition-aware training can reduce such cross-protocol shifts, no training can recover anatomy that was never acquired.

Several limitations remain. External validation covered adult glioma and convolutional backbones rather than other anatomies, thick-slice CT, or transformers. On ds007045, MNI-mapped reference masks limit boundary interpretation, and our spacing simulation used a single 2-mm Gaussian profile rather than clinical test--retest scans. Domain differences were cancelled by design, and native-grid accuracy remains bounded by the acquired thick-slice signal. Future work will evaluate multi-spacing clinical test--retest cohorts and pair physical-space conversion with acquisition-aware training.

\section{Conclusion}
We developed a training-free physical-space conversion that executes existing pretrained 3-D segmentation networks directly on the native grid of thick-slice brain MRI without retraining or resampling the acquired image. By deriving the physical scale of every spatial operation from the voxel spacing, the conversion recovered most of the accuracy of isotropic resampling for networks with discrete kernels and with continuous kernels defined in millimeters as well as for nnU-Net on two multicenter glioma cohorts. These results show that trained segmentation networks encode anatomy at the physical scale of their training data and that this scale is embedded in their entire spatial hierarchy. Isotropic resampling is needed mainly to restore this scale, whereas the effects of image resampling and of information lost during acquisition remain beyond it.


\begin{thebibliography}{34}
\bibitem{r8} K. Kamnitsas et al., ``\href{https://doi.org/10.1016/j.media.2016.10.004}{Efficient multi-scale 3D CNN with fully connected CRF for accurate brain lesion segmentation},'' \emph{Medical Image Analysis}, vol. 36, pp. 61--78, 2017.
\bibitem{r28} K. Chang et al., ``\href{https://doi.org/10.1093/neuonc/noz106}{Automatic assessment of glioma burden: a deep learning algorithm for fully automated volumetric and bidimensional measurement},'' \emph{Neuro-Oncology}, vol. 21, pp. 1412--1422, 2019.
\bibitem{r1} U. Baid et al., ``The RSNA-ASNR-MICCAI BraTS 2021 Benchmark on Brain Tumor Segmentation and Radiogenomic Classification,'' \href{https://arxiv.org/abs/2107.02314}{arXiv:2107.02314}, 2021.
\bibitem{r2} BraTS Organizers, ``The Brain Tumor Segmentation (BraTS) 2023 Challenge: Adult Glioma,'' official challenge resource, \href{https://www.synapse.org/Synapse:syn51156910/wiki/627000}{Synapse project syn51156910}, 2023.
\bibitem{r18} B. H. Menze et al., ``\href{https://doi.org/10.1109/TMI.2014.2377694}{The Multimodal Brain Tumor Image Segmentation Benchmark (BRATS)},'' \emph{IEEE Transactions on Medical Imaging}, vol. 34, pp. 1993--2024, 2015.
\bibitem{r3} B. Billot et al., ``\href{https://doi.org/10.1016/j.media.2023.102789}{SynthSeg: Segmentation of brain MRI scans of any contrast and resolution without retraining},'' \emph{Medical Image Analysis}, vol. 86, art. 102789, 2023.
\bibitem{r4} J. E. Iglesias et al., ``\href{https://doi.org/10.1126/sciadv.add3607}{SynthSR: A public AI tool to turn heterogeneous clinical brain scans into high-resolution T1-weighted images for 3D morphometry},'' \emph{Science Advances}, vol. 9, art. eadd3607, 2023.
\bibitem{r5} F. Isensee, P. F. Jaeger, S. A. A. Kohl, J. Petersen, and K. H. Maier-Hein, ``\href{https://doi.org/10.1038/s41592-020-01008-z}{nnU-Net: a self-configuring method for deep learning-based biomedical image segmentation},'' \emph{Nature Methods}, vol. 18, pp. 203--211, 2021.
\bibitem{r6} F. Isensee, T. Wald, C. Ulrich, M. Baumgartner, S. Roy, K. H. Maier-Hein, and P. F. J\"ager, ``\href{https://doi.org/10.1007/978-3-031-72114-4_47}{nnU-Net Revisited: A Call for Rigorous Validation in 3D Medical Image Segmentation},'' in \emph{MICCAI}, LNCS, vol. 15009, pp. 488--497, 2024.
\bibitem{r19} C. Zhao et al., ``\href{https://doi.org/10.1109/TMI.2020.3037187}{SMORE: A Self-Supervised Anti-Aliasing and Super-Resolution Algorithm for MRI Using Deep Learning},'' \emph{IEEE Transactions on Medical Imaging}, vol. 40, pp. 805--817, 2021.
\bibitem{r25} A. Gholipour et al., ``\href{https://doi.org/10.1109/TMI.2010.2051680}{Robust Super-Resolution Volume Reconstruction From Slice Acquisitions: Application to Fetal Brain MRI},'' \emph{IEEE Transactions on Medical Imaging}, vol. 29, pp. 1739--1758, 2010.
\bibitem{r26} J. Xu et al., ``\href{https://doi.org/10.1109/TMI.2023.3236216}{NeSVoR: Implicit Neural Representation for Slice-to-Volume Reconstruction in MRI},'' \emph{IEEE Transactions on Medical Imaging}, vol. 42, no. 6, pp. 1707--1719, 2023.
\bibitem{r9} I. Diaz et al., ``Learning from spatially inhomogenous data: resolution-adaptive convolutions for multiple sclerosis lesion segmentation,'' \href{https://arxiv.org/abs/2503.21829}{arXiv:2503.21829}, 2025.
\bibitem{r11} L. Henschel, D. K\"ugler, and M. Reuter, ``\href{https://doi.org/10.1016/j.neuroimage.2022.118933}{FastSurferVINN: Building resolution-independence into deep learning segmentation methods---A solution for HighRes brain MRI},'' \emph{NeuroImage}, vol. 251, art. 118933, 2022.
\bibitem{r12} S. Joutard, M. Pietsch, and R. Prevost, ``\href{https://doi.org/10.1007/978-3-031-72114-4_33}{HyperSpace: Hypernetworks for Spacing-Adaptive Image Segmentation},'' in \emph{MICCAI}, LNCS, vol. 15009, pp. 339--349, 2024.
\bibitem{r13} J. Wu et al., ``\href{https://doi.org/10.1148/rycan.250222}{TumorSynth: Integrated Brain Tumor and Tissue Segmentation on Brain MRI Scans of Any Resolution and Contrast},'' \emph{Radiology: Imaging Cancer}, vol. 8, no. 2, art. e250222, 2026.
\bibitem{r33} M. Inkawhich, N. Inkawhich, E. Davis, H. Li, and Y. Chen, ``\href{https://doi.org/10.1109/WACV51458.2022.00296}{The Untapped Potential of Off-the-Shelf Convolutional Neural Networks},'' in \emph{Proc. IEEE/CVF Winter Conf. Appl. Comput. Vis. (WACV)}, 2022, pp. 2907--2916.
\bibitem{r34} M. A. O. Zishan, J. Noor, and A. A. Rasel, ``Supersampling Stable Diffusion and Beyond: A Seamless, Training-Free Approach for Scaling Neural Networks Using Common Interpolation Methods,'' \href{https://arxiv.org/abs/2605.08698}{arXiv:2605.08698}, 2026.
\bibitem{r20} Z. Zhang, L. Zhang, W. Huang, Y. Wang, Z. Wang, G. Ning, and Y. Zhang, ``\href{https://doi.org/10.1016/j.media.2026.104219}{V2-Former: Towards volumetric framework for instance-level segmentation and prediction of fetal ventriculomegaly in anisotropic MRI},'' \emph{Medical Image Analysis}, art. 104219, 2026.
\bibitem{r21} H. Ravishankar, N. Paluru, P. Sudhakar, and P. K. Yalavarthy, ``\href{https://doi.org/10.1109/TMI.2025.3540546}{Information Geometric Approaches for Patient-Specific Test-Time Adaptation of Deep Learning Models for Semantic Segmentation},'' \emph{IEEE Transactions on Medical Imaging}, vol. 44, no. 6, pp. 2553--2567, 2025.
\bibitem{r22} D. W. Romero, R.-J. Bruintjes, J. M. Tomczak, E. J. Bekkers, M. Hoogendoorn, and J. C. van Gemert, ``\href{https://arxiv.org/abs/2110.08059}{FlexConv: Continuous Kernel Convolutions with Differentiable Kernel Sizes},'' in \emph{ICLR}, 2022.
\bibitem{r23} Z. Li et al., ``\href{https://openreview.net/pdf/53c47f849d1cd4d21b865caf7d774e07a5c42aa4.pdf}{Fourier Neural Operator for Parametric Partial Differential Equations},'' in \emph{ICLR}, 2021.
\bibitem{r24} J. Wang et al., ``\href{https://arxiv.org/abs/2611.14979}{Coarse-to-Fine 3D MRI Reconstruction via Resolution-Agnostic Neural Operators},'' in \emph{NeurIPS}, 2026.
\bibitem{r14} P. Y. Wen et al., ``\href{https://doi.org/10.1200/JCO.23.01059}{RANO 2.0: Update to the Response Assessment in Neuro-Oncology Criteria for High- and Low-Grade Gliomas in Adults},'' \emph{Journal of Clinical Oncology}, vol. 41, no. 33, pp. 5187--5199, 2023.
\bibitem{r30} Q. Liu et al., ``\href{https://doi.org/10.1109/TMI.2025.3533038}{Treatment-Aware Diffusion Probabilistic Model for Longitudinal MRI Generation and Diffuse Glioma Growth Prediction},'' \emph{IEEE Transactions on Medical Imaging}, vol. 44, pp. 2449--2462, 2025.
\bibitem{r15} P. Schmitt et al., ``\href{https://doi.org/10.1007/s11060-013-1051-4}{Effects of slice thickness and head rotation when measuring glioma sizes on MRI: in support of volume segmentation versus two largest diameters methods},'' \emph{Journal of Neuro-Oncology}, vol. 112, pp. 165--172, 2013.
\bibitem{r16} D. Vogl et al., ``\href{https://doi.org/10.1002/cam4.72445}{Quantification of the Impact of Slice Thickness on Volumetric Analysis of Brain Tumors},'' \emph{Cancer Medicine}, vol. 15, art. e72445, 2026.
\bibitem{r27} K. V. Hoebel et al., ``\href{https://doi.org/10.1148/ryai.2020190199}{Radiomics Repeatability Pitfalls in a Scan-Rescan MRI Study of Glioblastoma},'' \emph{Radiology: Artificial Intelligence}, vol. 3, art. e190199, 2021.
\bibitem{r29} L. Maier-Hein et al., ``\href{https://doi.org/10.1038/s41592-023-02151-z}{Metrics reloaded: recommendations for image analysis validation},'' \emph{Nature Methods}, vol. 21, no. 2, pp. 195--212, 2024.
\bibitem{r10} E. Buglakova, A. Archit, E. D'Imprima, J. Mahamid, C. Pape, and A. Kreshuk, ``\href{https://openaccess.thecvf.com/content/ICCV2025/html/Buglakova_Tiling_artifacts_and_trade-offs_of_feature_normalization_in_the_segmentation_ICCV_2025_paper.html}{Tiling Artifacts and Trade-offs of Feature Normalization in the Segmentation of Large Biological Images},'' in \emph{ICCV}, pp. 13109--13118, 2025.
\bibitem{r7} Z. Gong et al., ``\href{https://doi.org/10.1038/s41597-024-03634-0}{A Multi-Center, Multi-Parametric MRI Dataset of Primary and Secondary Brain Tumors},'' \emph{Scientific Data}, vol. 11, art. 789, 2024.
\bibitem{r17} E. Filimonova et al., ``\href{https://doi.org/10.1038/s41597-026-07953-2}{Glioblastoma MRI Dataset with Standardized Preprocessing, Expert-Validated Segmentation, and MGMT Profiling},'' \emph{Scientific Data}, vol. 13, art. 1213, 2026. Dataset snapshot used: OpenNeuro ds007045 v2.0.1, \href{https://doi.org/10.18112/openneuro.ds007045.v2.0.1}{doi:10.18112/openneuro.ds007045.v2.0.1}.
\bibitem{r31} P. E. Shrout and J. L. Fleiss, ``\href{https://doi.org/10.1037/0033-2909.86.2.420}{Intraclass correlations: Uses in assessing rater reliability},'' \emph{Psychological Bulletin}, vol. 86, pp. 420--428, 1979.
\bibitem{r32} J. M. Bland and D. G. Altman, ``\href{https://doi.org/10.1016/S0140-6736(86)90837-8}{Statistical methods for assessing agreement between two methods of clinical measurement},'' \emph{The Lancet}, vol. 327, no. 8476, pp. 307--310, 1986.
\end{thebibliography}
\end{document}


\begin{center}{\Large\bfseries \supplementtitle}\end{center}
\section*{S-I. Slice Profile at Fixed Spacing and Profile-Conditioned Adapter}
\subsection*{A. Slice profile at fixed spacing}
\begin{figure}[!ht]
\centering
\includegraphics[width=0.98\textwidth]{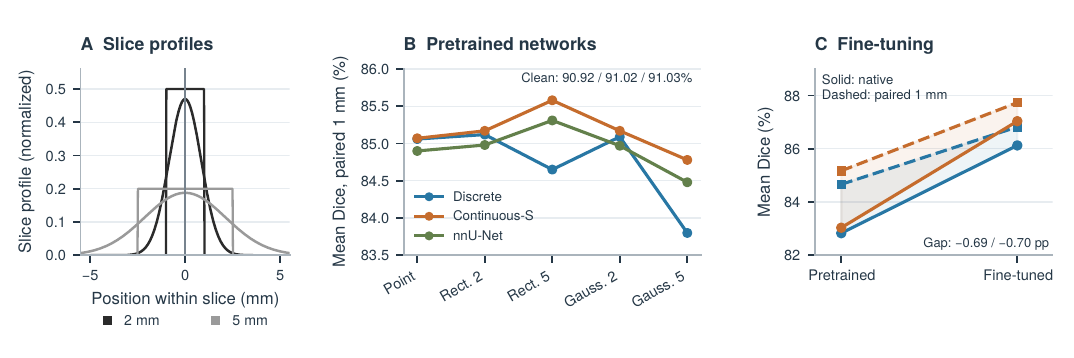}
\caption{Slice-profile simulation and fine-tuning. (A) Rectangular and Gaussian slice profiles (2- and 5-mm thickness) at fixed 6-mm slice centers. (B) Mean Dice (ET, TC, WT) of pretrained Discrete, Continuous-S, and nnU-Net with paired 1-mm inference; clean values refer to the original 1-mm volumes. (C) Native and paired Dice before and after fine-tuning (18,000 iterations; Section~S-VI), averaged over four simulated thick-slice conditions.}\label{fig:s1}
\end{figure}

At a fixed 6-mm spacing with shared slice centers, five slice profiles were compared on the 90 BraTS validation patients (i.e., point sampling, 2- and 5-mm rectangular profiles, and 2- and 5-mm Gaussian profiles). Accuracy with paired 1-mm inference varied with the slice profile (Fig.~\ref{fig:s1}A--B). For nnU-Net, mean Dice was 84.90\% for point sampling, 84.98\%/85.31\% for 2-/5-mm rectangular profiles, and 84.97\%/84.48\% for 2-/5-mm Gaussian profiles. Continuous-S followed the same pattern (85.07\%, 85.17\%/85.58\%, and 85.17\%/84.78\%, respectively), whereas Discrete showed steeper declines at 5~mm. The slice profile therefore changes the measured signal even when slice spacing and the inference grid are fixed.

\subsection*{B. Adapter operator and implementation}
The profile-conditioned adapter is evaluated for Discrete and Continuous-S along the through-plane axis. It uses a smooth covariance $C_\sigma(a,b)=\exp[-(a-b)^2/(2\sigma^2)]$. For measurement centers $z_i,z_j$ and query $q$, the declared profile determines

\begin{equation}
\begin{aligned}
c_{\psi,j}(q)&=\int \psi_t(u)C_\sigma(q,z_j+u)\,du,\\
K_{\psi,ij}&=\iint \psi_t(u)\psi_t(v)C_\sigma(z_i+u,z_j+v)\,du\,dv\\
&\quad+\lambda\mathbf1_{i=j}.
\end{aligned}
\end{equation}
We solve $\mathbf a=K_\psi^{-1}c_\psi(q)$ and $\mathbf b=K_\psi^{-1}\mathbf1$, then use constant-preserving weights $w_\psi=\mathbf a+\mathbf b(1-\mathbf1^\mathsf T\mathbf a)/(\mathbf1^\mathsf T\mathbf b)$. Gaussian integrals are analytic, whereas rectangular profiles use 32-point Gauss-Legendre quadrature. Cholesky solves use double precision. The corrected input becomes

\begin{equation}
Q_\psi(y;q)=Q_{\mathrm{tri}}(y;q)
+\alpha_m\sum_j\big[w_{\psi,j}(q)-w_{\delta,j}(q)\big]y_j.
\end{equation}
Here $w_\delta$ uses the same estimator with a point-measurement profile. The difference isolates the profile contribution and vanishes for point sampling. Each MRI modality learns a gate $\alpha_m$, covariance length $\sigma_m$, and regularizer $\lambda_m$, which gives 12 parameters in total. Gates start at zero, preserving the original network. The estimate uses five neighboring slice centers by default, with in-plane linear interpolation. At 6-mm spacing these observations span 24~mm while the 1-mm sampling positions stay fixed. The linear correction is compiled into the first convolution, and later layers are unchanged. Kernel parameterization and acquisition conditioning are therefore independently controlled.

\subsection*{C. Adapter training and inference}
The adapter experiment froze each backbone and learned its 12 adapter parameters for 20 epochs of 900 updates, cycling each case through the five profiles. AdamW used learning rates $10^{-3}$ to $10^{-5}$, zero weight decay, batch one, and BF16, and the final epoch was selected. Correct-profile and swapped-profile inference used the same adapter and input, and the swapped condition exchanged 2- and 5-mm thickness within each profile family. The adapter loss used nonnegative preprocessed labels, restricting its supervision to the retained preprocessing mask. The condition without adapter reuses the pretrained native-grid network after physical-space conversion. Each thick-slice acquisition was simulated before patch extraction. Native logits were evaluated at the original 1-mm label coordinates.

\subsection*{D. Adapter results}
The profile-conditioned adapter raised native Dice from 82.83\% to 84.34\% for Discrete and from 83.04\% to 84.81\% for Continuous-S (Table~\ref{tab:profile}). With swapped profiles (i.e., 2- and 5-mm thickness exchanged within each profile family), Dice was 84.38\% and 84.64\%, respectively, consistent with generic through-plane smoothing rather than profile-specific inversion.
\begin{table}[!ht]
\caption{Profile-conditioned adapter: mean Dice of 90 patients at 6-mm spacing}\label{tab:profile}
\centering\small\setlength{\tabcolsep}{6pt}
\begin{tabular}{llrrrr}
\toprule Backbone & Adapter & ET Dice & TC Dice & WT Dice & Mean Dice \\ \midrule
Discrete & None & 75.56 & 84.83 & 88.11 & 82.83 \\
 & Correct profile & 76.77 & 85.91 & 90.34 & 84.34 \\
 & Swapped profile & 76.83 & 86.07 & 90.22 & 84.38 \\
\addlinespace[2pt]
Continuous-S & None & 76.10 & 85.36 & 87.64 & 83.04 \\
 & Correct profile & 77.52 & 86.69 & 90.22 & 84.81 \\
 & Swapped profile & 77.26 & 86.56 & 90.08 & 84.64 \\
\bottomrule
\end{tabular}
\begin{minipage}{.98\textwidth}\footnotesize\vspace{3pt}
Values are percent, averaged over rectangular/Gaussian 2/5-mm profiles. The weights of each pretrained network were kept fixed, and its 12 adapter parameters were trained separately. Swapped profile exchanges 2- and 5-mm thickness. Adapter supervision excludes preprocessor-marked background.
\end{minipage}
\end{table}
\section*{S-II. Identity checks on the 1-mm grid and sampling details}
Layer probes sampled up to eight channels at 125 fixed physical positions. nnU-Net padding diagnostics used the pilot and the largest and median prior WT false-positive-volume gaps, followed by all 29 cases. Identity tests used absolute and relative tolerances of $10^{-5}$. All three complete 1-mm pilot tests had maximum logit error zero and native repeat Dice one. Paired bootstrap intervals used 10,000 patient draws for accuracy, ds007045 ICC, and the comparison with the clean 1-mm input, and 2,000 draws for the spacing comparison, with seed 52. Boundary comparisons use pairs that are measurable in both conditions, whereas overlap and volume comparisons retain the full cohort. Agreement compares native and paired predictions of the same scan, whereas reproducibility compares simulated acquisitions of the same anatomy at different slice spacings. Clean and thick-slice acquisitions are also compared in terms of accuracy. In the MOTUM factorial ablation, the stride gain of Continuous-C was smaller than that of Discrete ($-4.09$~pp, 95\% CI $-6.69$ to $-1.99$) and Continuous-S ($-2.44$~pp, 95\% CI $-4.32$ to $-0.57$).

Runtime and peak memory on an RTX 4080 cover sliding windows, mirroring, and fusion. On ds007045, native-grid inference of nnU-Net had a median native-to-paired runtime ratio of 4.36$\times$ overall (10.36 vs.\ 2.41~s) and 4.26$\times$ for the 316 scans with slice spacing of at least 3~mm. At in-plane spacing below 0.40~mm ($n=21$, identical window counts), it was 13.58$\times$ slower (31.94 vs.\ 2.00~s; peak memory 3,191 vs.\ 1,608~MiB), because the compiled first-layer kernels spanned 7--11 instead of 3 voxels in-plane. At in-plane spacing of at least 0.75~mm ($n=13$), the ratio was 0.99$\times$ (2.24 vs.\ 2.40~s).

\clearpage
\section*{S-III. Padding in Converted nnU-Net}

\begin{figure}[!ht]
\centering
\includegraphics[width=0.85\textwidth]{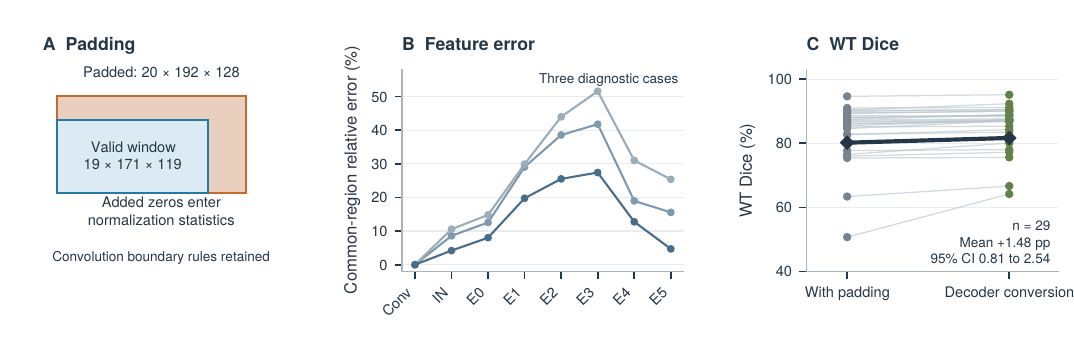}
\caption{Padding error in nnU-Net and its removal by decoder conversion. (A) Padding added to a converted window. (B) Relative feature error in the common region of each layer for three diagnostic cases. (C) Native WT Dice of all 29 patients with padding and with decoder conversion.}\label{fig:s2}
\end{figure}

Applying physical-space conversion to nnU-Net on MOTUM revealed an error that is absent from the interpolation-based decoders of Discrete, Continuous-S, and Continuous-C. When converted windows were padded to a size divisible by the total stride, the first-convolution outputs remained exact, but the padded voxels entered the statistics of the first instance-normalization layer (Fig.~\ref{fig:s2}). Padding added 15.2\% voxels on average (9.8\%--27.5\%). In three diagnostic cases, computing these statistics without the padded voxels reduced the relative feature error of the normalization layer from 4.2\%--10.7\% to approximately $10^{-7}$.

Decoder conversion removes this padding by cropping decoder outputs to the skip size. It improved native WT accuracy without altering any of the 29 paired 1-mm predictions. Native WT Dice rose by 1.48~pp (95\% CI, 0.81--2.54; ET $+0.04$~pp, 95\% CI $-0.48$ to 0.64), WT false-positive volume fell from 43.0 to 34.6~mL, and HD95 dropped from 11.38 to 10.79~mm.

\section*{S-IV. ds007045 Sensitivity Analysis and Examples}

\begin{figure}[!ht]
\centering
\includegraphics[width=0.98\textwidth]{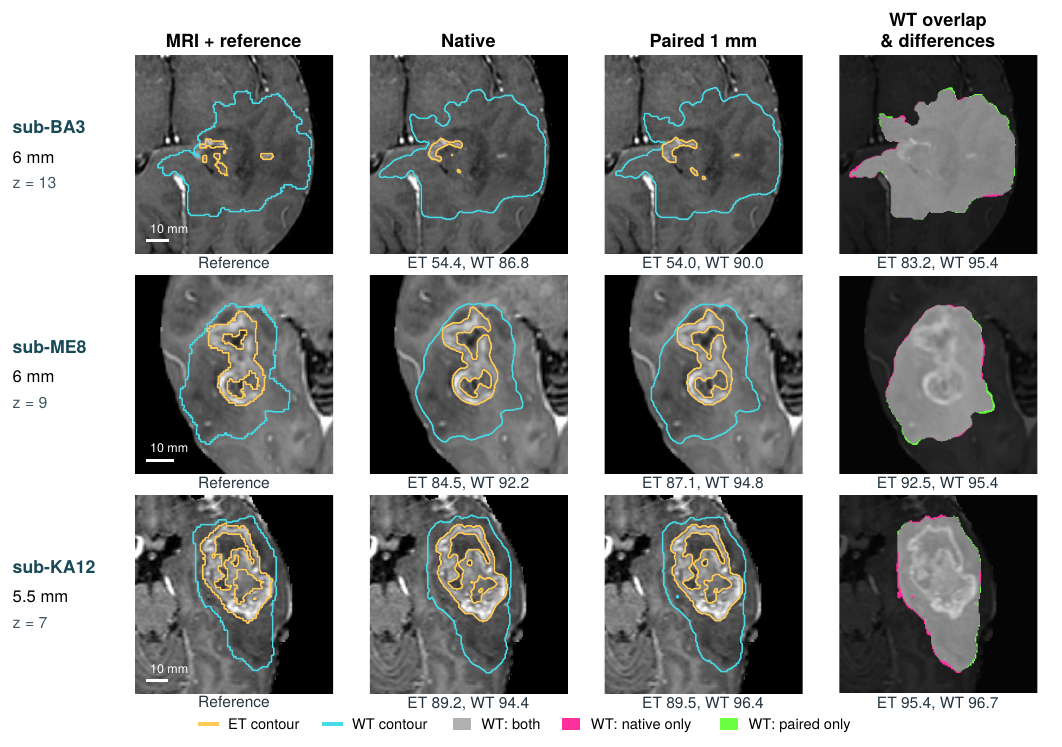}
\caption{Pretrained Discrete predictions for three patients in the ds007045 external cohort. Each row shows the axial T1ce slice with the largest annotated enhancing area on the native T2 grid. Among unflagged thick-slice scans ($\ge$3~mm), sub-BA3 is the first patient in cohort order, while sub-ME8 and sub-KA12 lie nearest the lower and upper quartiles of WT volume in the reference segmentation. Beneath columns 2 and 3, whole-volume ET and WT Dice (\%) are measured against the reference segmentation. Column 4 shows WT shared by both predictions (gray), native only (magenta), and paired only (green); its Dice values compare the predictions directly.}\label{fig:s3}
\end{figure}

In the 345 ds007045 scans without quality-control flags, native-minus-paired mean Dice was $-1.38$, $-1.49$, and $-2.41$~pp for Discrete, Continuous-S, and nnU-Net, compared with $-1.44$, $-1.55$, and $-2.52$~pp in all 362 scans. Fig.~\ref{fig:s3} shows where the native and paired predictions of Discrete differ in three patients.

\section*{S-V. Complete Pretrained-Weight Simulation Results}

This section lists the complete pretrained-weight simulation results summarized in Section~IV-C and Fig.~4 of the main text. All simulations used the 1,000-epoch checkpoints, the 100 BraTS validation scans (90 patients), and a 2-mm Gaussian slice profile. Table~\ref{tab:s2} reports accuracy on the 6-mm acquisition, Table~\ref{tab:s3} compares the 6-mm acquisition with the clean 1-mm input, and Tables~\ref{tab:s4} and \ref{tab:s5} compare 6-mm with 2-mm slice spacing. All differences are the coarser minus the finer acquisition.

\begin{table}[!ht]
\caption{Accuracy of pretrained networks on the simulated 6-mm acquisition (2-mm Gaussian profile; $n=90$)}\label{tab:s2}
\centering\small\setlength{\tabcolsep}{6pt}
\begin{tabular}{llrrr}
\toprule Model & Inference & ET Dice & TC Dice & WT Dice \\ \midrule
Discrete & Native & 75.39 & 84.79 & 88.59 \\
 & Paired 1 mm & 77.56 & 86.90 & 90.80 \\
Continuous-S & Native & 76.51 & 85.86 & 88.11 \\
 & Paired 1 mm & 77.54 & 87.30 & 90.66 \\
nnU-Net & Paired 1 mm & 77.56 & 86.84 & 90.51 \\
\bottomrule
\end{tabular}
\begin{minipage}{.98\textwidth}\footnotesize\vspace{3pt}
Patient-macro Dice (\%) against the reference segmentation without additional post-processing. Native-grid predictions of nnU-Net were not generated for this simulation.
\end{minipage}
\end{table}

\begin{table}[!ht]
\caption{WT volume of pretrained networks on the simulated 6-mm acquisition versus the clean 1-mm input ($n=90$)}\label{tab:s3}
\centering\small\setlength{\tabcolsep}{5pt}
\begin{tabular}{llrrrrrr}
\toprule Model & Inference & Clean & Thick slice & Bias [95\% CI] & sAVD & ICC(A,1) & 95\% LoA \\ \midrule
Discrete & Native & 93.23 & 105.52 & $+12.29$ [11.00, 13.62] & 13.69 & 0.9701 & $-0.31$, 24.89 \\
 & Paired 1 mm & 93.23 & 100.51 & $+7.28$ [6.39, 8.21] & 8.75 & 0.9880 & $-1.44$, 16.00 \\
Continuous-S & Native & 92.91 & 105.88 & $+12.97$ [11.52, 14.54] & 14.61 & 0.9658 & $-1.55$, 27.49 \\
 & Paired 1 mm & 92.91 & 100.35 & $+7.44$ [6.56, 8.38] & 9.27 & 0.9876 & $-1.40$, 16.28 \\
nnU-Net & Paired 1 mm & 93.35 & 101.13 & $+7.77$ [6.86, 8.72] & 9.60 & 0.9869 & $-1.13$, 16.68 \\
\bottomrule
\end{tabular}
\begin{minipage}{.98\textwidth}\footnotesize\vspace{3pt}
Both predictions come from the same pretrained network; the clean input is always segmented on the 1-mm grid. Volumes, bias, and LoA: mL (thick slice minus clean); sAVD: \%. Bias CIs used 10,000 patient-level bootstrap draws. This comparison changes slice spacing and slice profile together and cannot isolate the effect of spacing.
\end{minipage}
\end{table}

\begin{table}[!ht]
\caption{Volume agreement of pretrained networks between 6-mm and 2-mm slice spacing at a fixed 2-mm Gaussian profile ($n=90$)}\label{tab:s4}
\centering\small\setlength{\tabcolsep}{4pt}
\begin{tabular}{llrrrrrr}
\toprule Model & ROI & 2 mm & 6 mm & Bias [95\% CI] & sAVD & ICC(A,1) [95\% CI] & 95\% LoA \\ \midrule
Discrete & ET & 21.89 & 23.51 & $+1.62$ [1.31, 1.95] & 11.42 & 0.9940 [0.9892, 0.9965] & $-$1.40, 4.64 \\
 & TC & 34.37 & 36.15 & $+1.78$ [1.44, 2.09] & 7.78 & 0.9966 [0.9950, 0.9976] & $-$1.34, 4.89 \\
 & WT & 95.77 & 100.51 & $+4.74$ [4.19, 5.37] & 5.54 & 0.9950 [0.9929, 0.9964] & $-$0.87, 10.36 \\
Continuous-S & ET & 21.89 & 23.43 & $+1.54$ [1.25, 1.84] & 13.12 & 0.9945 [0.9902, 0.9967] & $-$1.31, 4.40 \\
 & TC & 34.75 & 36.53 & $+1.78$ [1.45, 2.09] & 8.65 & 0.9966 [0.9950, 0.9977] & $-$1.26, 4.82 \\
 & WT & 95.43 & 100.35 & $+4.92$ [4.34, 5.59] & 5.99 & 0.9947 [0.9921, 0.9963] & $-$0.86, 10.70 \\
nnU-Net & ET & 22.04 & 23.76 & $+1.72$ [1.38, 2.06] & 10.10 & 0.9930 [0.9878, 0.9959] & $-$1.52, 4.95 \\
 & TC & 34.55 & 36.26 & $+1.71$ [1.23, 2.15] & 8.36 & 0.9951 [0.9917, 0.9972] & $-$2.71, 6.14 \\
 & WT & 96.15 & 101.13 & $+4.98$ [4.39, 5.62] & 6.06 & 0.9947 [0.9924, 0.9962] & $-$0.74, 10.70 \\
\bottomrule
\end{tabular}
\begin{minipage}{.98\textwidth}\footnotesize\vspace{3pt}
Paired 1-mm inference with identical resampling, sliding windows, and threshold. Volumes, bias, and LoA: mL; bias and LoA are 6-mm minus 2-mm spacing; sAVD: \%. CIs of bias and ICC used 2,000 patient-level bootstrap draws. sAVD is 0\% for patients with both volumes empty.
\end{minipage}
\end{table}

\begin{table}[!ht]
\caption{Overlap and boundary agreement of pretrained networks between 6-mm and 2-mm slice spacing ($n=90$)}\label{tab:s5}
\centering\small\setlength{\tabcolsep}{5pt}
\begin{tabular}{llrrrrrr}
\toprule Model & ROI & Dice & ASSD & HD95 & $n_f$ & Empty & Both empty \\ \midrule
Discrete & ET & 86.08 & 0.92 & 2.57 & 90/90 & 0 & 0 \\
 & TC & 93.21 & 0.86 & 2.35 & 90/90 & 0 & 0 \\
 & WT & 95.68 & 0.55 & 2.21 & 90/90 & 0 & 0 \\
Continuous-S & ET & 85.31 & 0.89 & 2.48 & 89/90 & 1 & 0 \\
 & TC & 93.11 & 0.79 & 2.22 & 90/90 & 0 & 0 \\
 & WT & 95.63 & 0.57 & 2.20 & 90/90 & 0 & 0 \\
nnU-Net & ET & 86.66 & 0.78 & 2.56 & 90/90 & 0 & 1 \\
 & TC & 92.63 & 0.81 & 2.63 & 90/90 & 0 & 0 \\
 & WT & 95.52 & 0.57 & 1.96 & 90/90 & 0 & 0 \\
\bottomrule
\end{tabular}
\begin{minipage}{.98\textwidth}\footnotesize\vspace{3pt}
Prediction Dice (\%) compares the two predictions of the same patient, not the reference segmentation. ASSD and HD95 (mm) are computed between the two predictions; $n_f$ counts patients with finite boundary distances. Empty counts patients with at least one single-empty pair; both-empty pairs take 100\% Dice and 0~mm distance.
\end{minipage}
\end{table}

\section*{S-VI. Mixed-Acquisition Fine-Tuning}

\subsection*{A. Training}
Fine-tuning initialized each model from its 1-mm checkpoint and updated all weights for 18,000 iterations (20 epochs of 900 updates), drawing 20\% clean 1-mm volumes and 80\% simulated thick-slice volumes. Spacings of 2, 4, and 6~mm were paired with thicknesses $\{1,2\}$, $\{2,4\}$, and $\{2,5\}$~mm across both profile families. For thick-slice volumes, Discrete and Continuous-S were trained equally with native-grid and paired 1-mm inference under shared weights, whereas nnU-Net always received paired 1-mm inputs. Thick-slice volumes were simulated before cropping and supervised at 1-mm label coordinates, sharing cases, crops, acquisitions, flips, and masks across models (retaining anatomical background and masking out-of-bounds padding). Training used AdamW with learning rates $10^{-4}$ to $10^{-6}$ and weight decay $10^{-4}$, BCE plus soft Dice, batch one, mixed precision, and gradient clipping at one, and the final checkpoint was evaluated. Accuracy summaries weight the four simulated thick-slice conditions (2- and 5-mm rectangular and Gaussian profiles) and three regions equally, averaging finite HD95 within each of the 12 cells before pooling.

\subsection*{B. Accuracy and reproducibility after fine-tuning}
Fine-tuning improved all five pathways (Fig.~\ref{fig:s1}C, Table~\ref{tab:training}). The native-to-paired gaps fell to $-0.69$~pp (Discrete) and $-0.70$~pp (Continuous-S), and paired Dice of nnU-Net and Continuous-S differed by 0.15~pp (95\% CI $-0.15$ to 0.43). Clean 1-mm Dice changed from 90.92\% to 90.40\% for Discrete, 91.02\% to 91.28\% for Continuous-S, and 91.03\% to 90.53\% for nnU-Net.

\begin{table}[!ht]
\caption{Accuracy after fine-tuning ($n=90$)}\label{tab:training}
\centering\footnotesize\setlength{\tabcolsep}{1.4pt}
\begin{tabular}{lrrrrrrrr}
\toprule Model / inference & ET & TC & WT & Mean & $\Delta$ & HD95 & Empty & Miss \\ \midrule
Discrete, native & 78.94 & 88.33 & 91.11 & 86.13 & $+3.30$ & 4.30 & 12 & 0 \\
\addlinespace[1pt]
Discrete, paired 1 mm & 80.25 & 88.51 & 91.71 & 86.82 & $+2.16$ & 4.22 & 12 & 0 \\
\addlinespace[1pt]
Continuous-S, native & 80.17 & 89.43 & 91.52 & 87.04 & $+4.00$ & 3.82 & 14 & 8 \\
\addlinespace[1pt]
Continuous-S, paired 1 mm & 81.39 & 89.87 & 91.95 & 87.74 & $+2.56$ & 3.82 & 12 & 8 \\
\addlinespace[1pt]
nnU-Net, paired 1 mm & 81.85 & 89.82 & 92.00 & 87.89 & $+2.95$ & 4.03 & 8 & 4 \\
\bottomrule
\end{tabular}
\begin{minipage}{.99\columnwidth}\footnotesize\vspace{3pt}
Dice: \%; $\Delta$: change in Mean Dice from the pretrained network (pp); HD95: mm (averaged over 12 region--acquisition cells). All models were fine-tuned for 18,000 iterations. nnU-Net was evaluated only with paired 1-mm inference, using the same linear resampling as Discrete and Continuous-S. Empty and Miss list single-empty and missed counts across 1,080 cells ($90\text{ patients}\times3\text{ regions}\times4\text{ acquisitions}$).
\end{minipage}
\end{table}

\begin{figure}[!ht]
\centering
\includegraphics[width=0.98\textwidth]{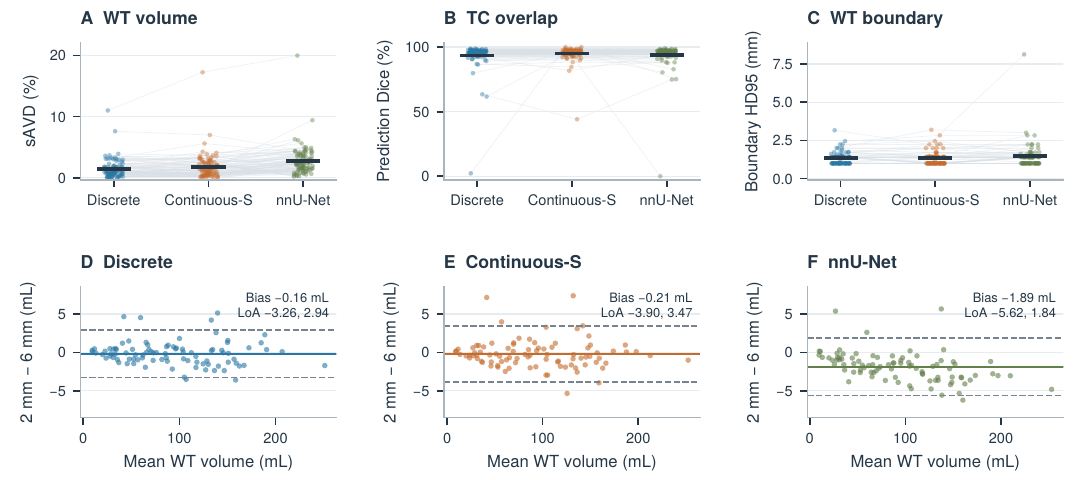}
\caption{Reproducibility across slice spacing. A 2-mm Gaussian profile is fixed while slice spacing changes from 2 to 6~mm ($n=90$ patients). All three fine-tuned models used paired 1-mm inference with the same linear resampling. Between-model differences reflect the fine-tuned pipelines, not architecture alone. Native-grid results appear in Table~\ref{tab:consistency}. (A--C) Patient-paired WT sAVD, TC prediction Dice, and WT boundary HD95. (D--F) WT Bland--Altman plots (volume at 2-mm minus 6-mm spacing; note that this sign is opposite to the coarser-minus-finer convention of the main text) with bias and 95\% limits of agreement (LoA).}\label{fig:s4}
\end{figure}

With a fixed 2-mm Gaussian profile and slice spacing changed from 2 to 6~mm, the fine-tuned pipelines differed in reproducibility despite nearly identical accuracy (Fig.~\ref{fig:s4}, Table~\ref{tab:consistency}). Paired WT sAVD was 1.47\% for Discrete, 1.79\% for Continuous-S, and 2.80\% for nnU-Net, with differences from nnU-Net of $-1.33$~pp (95\% CI $-1.70$ to $-0.95$) and $-1.00$~pp (95\% CI $-1.33$ to $-0.68$). The WT volume bias at 6-mm relative to 2-mm spacing was 0.16, 0.21, and 1.89~mL, compared with 4.74--4.98~mL for the pretrained networks (Table~\ref{tab:s4}). Discrete and Continuous-S were fine-tuned with both native-grid and paired 1-mm inference, whereas nnU-Net saw the same simulated acquisitions only with paired 1-mm inputs, so these differences compare complete training and inference pipelines rather than isolated architectures.

\begin{table}[!ht]
\caption{Reproducibility of fine-tuned networks across slice spacing ($n=90$)}\label{tab:consistency}
\centering\footnotesize\setlength{\tabcolsep}{2.2pt}
\begin{tabular*}{.99\columnwidth}{@{\extracolsep{\fill}}llrrrrr@{}}
\toprule Model / inference & ROI & sAVD & Dice & ASSD & HD95 & Empty \\ \midrule
Discrete, native & ET & 8.17 & 85.76 & 0.67 & 2.20 & 0 \\
 & TC & 5.98 & 92.74 & 0.57 & 1.77 & 0 \\
 & WT & 1.80 & 95.49 & 0.55 & 1.68 & 0 \\
\addlinespace[1pt]
Discrete, paired 1 mm & ET & 6.48 & 87.49 & 0.64 & 2.41 & 0 \\
 & TC & 4.91 & 93.51 & 0.61 & 2.47 & 0 \\
 & WT & 1.47 & 96.40 & 0.43 & 1.34 & 0 \\
\addlinespace[1pt]
Continuous-S, native & ET & 10.53 & 85.12 & 0.92 & 2.40 & 2 \\
 & TC & 8.98 & 92.58 & 0.55 & 1.69 & 2 \\
 & WT & 1.80 & 95.72 & 0.52 & 1.62 & 0 \\
\addlinespace[1pt]
Continuous-S, paired 1 mm & ET & 6.94 & 88.93 & 0.54 & 1.65 & 0 \\
 & TC & 4.55 & 95.01 & 0.46 & 1.36 & 0 \\
 & WT & 1.79 & 96.42 & 0.42 & 1.34 & 0 \\
\addlinespace[1pt]
nnU-Net, paired 1 mm & ET & 9.03 & 88.26 & 0.50 & 1.82 & 1 \\
 & TC & 7.32 & 93.80 & 0.51 & 1.84 & 1 \\
 & WT & 2.80 & 96.25 & 0.45 & 1.46 & 0 \\
\bottomrule
\end{tabular*}\par
\begin{minipage}{.99\columnwidth}\footnotesize\vspace{3pt}
sAVD/Dice: \%; ASSD/HD95: mm (2-mm Gaussian thickness; spacing 2 vs.\ 6~mm). Empty lists single-empty disagreement ($n_f = 90 - \text{Empty}$); both-empty pairs (two each for Continuous-S paired ET/TC, one for nnU-Net paired ET) take 100\% Dice and 0~mm distance.
\end{minipage}
\end{table}

\section*{S-VII. Training, Preprocessing, and Evaluation Details}
\textbf{Training.} All four networks were trained from scratch on the internal BraTS training set of 900 scans (816 patients). Patches of $128\times160\times112$ voxels were sampled on the 1-mm grid with a batch size of 2 for 250 iterations per epoch. The loss combined binary cross-entropy and soft Dice over the three nested regions with deep supervision. Optimization used Nesterov stochastic gradient descent (i.e., initial learning rate 0.01, momentum 0.99, and weight decay $3\times10^{-5}$), and the learning rate followed polynomial decay with an exponent of 0.9. Data augmentation followed the nnU-Net defaults on the fixed 1-mm training grid (e.g., rotation, scaling, mirroring, intensity perturbation, noise, blur, and simulated low resolution). nnU-Net v2.8.1 was trained with the official implementation in its \texttt{3d\_fullres} configuration rather than obtained as released weights. Each network was trained for 1,000 epochs, and the final checkpoint was used. The internal validation set of 100 scans (90 patients) therefore did not influence checkpoint selection.

\textbf{Preprocessing.} MOTUM images were used as released without additional registration or skull stripping. The brain support of MOTUM was defined as the union of nonzero voxels across the four modalities after hole filling. For ds007045, each native modality was first registered to the MNI152 brain image of the same modality released for that patient. Registration used the SimpleITK ImageRegistrationMethod with Mattes mutual information, and the rigid or affine candidate with the higher same-modality correlation was selected. The composed transforms then aligned native T1, T1ce, and FLAIR to the native T2 grid. MRI intensities were interpolated linearly, whereas brain support masks and tumor labels were interpolated by nearest neighbor. Tumor labels were mapped only for evaluation and were not used for registration or inference. The brain support of ds007045 was defined as the nonzero region of the released skull-stripped MNI152 T2 image after mapping to native T2.

\textbf{Quality control of ds007045.} Seventeen patients had been flagged for quality control before inference. Most of them ($n=14$) showed partial T1 signal loss with low same-modality correlation. The remaining three showed incomplete coverage of the tumor label ($n=2$) or of the brain with low T2 correlation ($n=1$) within the native field of view.

\textbf{Counting of distance metrics.} Distance means were computed over cases with finite distances, and the number of these cases is reported as $n_f$. Cases without a finite distance were counted separately as missed targets (i.e., nonempty label with empty prediction) or as single-empty cases (i.e., one empty mask, including false positives on empty labels). Pairs in which both masks were empty received a Dice of 100\% and a distance of 0~mm.